\documentclass[aps, prb, onecolumn, nofootinbib, citeautoscript, 10pt]{revtex4-2}

\usepackage[papersize={8.5in,11in}]{geometry}
\usepackage[colorlinks=true]{hyperref}
\hypersetup{colorlinks=true, linkcolor=blue, citecolor=blue, urlcolor=blue}
\usepackage{amsmath,amssymb,float,multirow}
\usepackage{dcolumn}
\usepackage[tight]{subfigure}
\usepackage[dvipsnames]{xcolor}
\usepackage{tabularx, graphicx}
\usepackage{bm,array,physics}

\def \nn{\nonumber \\}
\newcommand{\bk}{\mathbf{k}}
\newcommand{\bp}{\mathbf{p}}
\newcommand{\bq}{\mathbf{q}}

\newcommand{\ba}{\mathbf{a}}
\newcommand{\bOmega}{\bar{\Omega}}
\newcommand{\bbq}{\bar{q}}

\begin{document}

\title{Collective modes of critical Fermi surfaces: transverse gauge fields and the Ising-nematic critical point}

\author{Ipsita Mandal}
\email{ipsita.mandal@snu.edu.in}
\affiliation{Department of Physics, Shiv Nadar Institution of Eminence (SNIoE), Gautam Buddha Nagar, Uttar Pradesh 201314, India}

\begin{abstract}
We study the collective modes of two-dimensional critical Fermi surfaces coupled to transverse gapless gauge fields, considering a single gauge field and the two gauge fields of the deconfined Mott and metal-metal transitions, and we revisit the Ising-nematic critical point. Using the quantum Boltzmann equation for the generalised distribution function, we include the transverse vertex on the entire Fermi surface and fix the normalisation and frequency dependence of the generalised Landau interaction. The kinetic equation becomes a tight-binding chain in angular-momentum space, whose exact mode condition separates the discrete modes from the particle-hole continuum. At long wavelengths, the chain confines all its eigenstates, which yields infinitely many linearly dispersing modes, namely the zero sound, a shear mode, and their overtones. The shear mode also exists at the Ising-nematic critical point, where earlier truncated analyses have missed it, and the collisional damping is much weaker than previously reported. The self-consistent gauge field expels the transverse current of the shear mode, but the shear mode of spinful spinons retains a spin current. The self-consistent order parameter makes the Ising-nematic modes depend on the direction of the momentum relative to the nematic axes. The discrete modes distinguish the points of the line of fixed points of the renormalisation-group flow. The Coulomb interaction converts the zero sound into a weakly damped plasmon, and thermal gauge fluctuations drive the modes into a hydrodynamic regime. The modes remain long-lived because forward scattering cancels in the kinetic equation.
\end{abstract}

\maketitle

\tableofcontents

\section{Introduction}
\label{secintro}

Metals in which a Fermi surface survives while the Landau quasiparticles are destroyed, often referred to as non-Fermi liquids (NFLs) or critical Fermi surfaces, have been a central theme of the theory of strongly correlated electrons for several decades \cite{ips-book, holstein, reizer, leenag, polchinski, ALTSHULER, SSLee, metlsach1, metlsach, Lee-Dalid, ips-uv-ir1, ips-nfl-u1}. Two paradigmatic routes lead to such states in two spatial dimensions. In the first, finite-density fermions couple to the order parameter of a quantum critical point (QCP), as at the Ising-nematic transition \cite{metlsach1, Lee-Dalid, ips-uv-ir1}. In the second, they couple to the transverse components of a gapless gauge field \cite{holstein, reizer, leenag, polchinski, SSLee}. The latter situation is realised by the spinon Fermi surface of $U(1)$ spin liquids, which has been proposed for the organic compound $\kappa$-(BEDT-TTF)$_2$Cu$_2$(CN)$_3$ \cite{MOTRUNICH, LEE_U1, nave2007transport}, by the composite Fermi liquid of the half-filled Landau level \cite{hlr, kim_qbe}, by gauge theories of the normal state of the cuprates \cite{baskaran, larkin, PhysRevLett.63.680, leenag, PALEE}, and by the critical points of the deconfined Mott and metal-metal transitions, which are described by $U(1)\times U(1)$ gauge theories \cite{zou-chowdhury1, zou-chowdhury2}.

At the level of the low-energy patch theory, the two problems are closely related. Ref.~\cite{metlsach1} has shown that the Ising-nematic QCP and the Fermi surface coupled to a $U(1)$ gauge field are described by the same two-patch field theory, which differs only in the relative sign of the couplings to the two antipodal patches. The gauge field couples to the current, whose sign is reversed between the patches, while the nematic order parameter couples to the density. This sign controls the physics whenever the two patches are combined, for instance in the $2k_F$ singularities \cite{metlsach1, ips-nfl-u1}, and it leads to qualitatively different renormalisation-group (RG) flows for multiple gauge fields \cite{ips-nfl-u1, zou-chowdhury1}. Controlled approaches to these theories include the large-$N$ expansion \cite{ALTSHULER, polchinski}, whose limitations have been exposed in Ref.~\cite{SSLee}, the modification of the boson dispersion \cite{nayak, mross}, and the dimensional regularisation obtained by tuning the codimension of the Fermi surface \cite{Lee-Dalid, ips-uv-ir1, ips-uv-ir2}, which has been applied to transverse gauge fields in Ref.~\cite{ips-nfl-u1}.

Since the Fermi surface survives, its deformations support collective modes. In a Fermi liquid, these are obtained from Landau's kinetic equation, which yields the zero sound in the $\ell = 0$ angular-momentum channel \cite{pines} and, for sufficiently strong interactions, a shear sound with transverse current fluctuations \cite{Khoo_2019}. For a critical Fermi surface, the kinetic equation cannot rely on quasiparticles. A closed equation nevertheless exists for a generalised distribution function, integrated over the momentum normal to the Fermi surface \cite{prange}. Ref.~\cite{kim_qbe} has used this construction to derive the quantum Boltzmann equation (QBE) for composite fermions coupled to a gauge field, and has shown that the singular self-energy cancels against the generalised Landau interaction for smooth deformations, but not for rough ones. Ref.~\cite{nave2007transport} has applied the same formalism to the transport of a spinon Fermi surface. These works have treated the small-angle region of the Landau interaction, and the collective modes have been analysed without the collision integral \cite{kim_qbe}. More recently, the density fluctuations of solvable lattice models of critical Fermi surfaces have been studied in Ref.~\cite{debanjan}, and Ref.~\cite{else} has argued that the emergent conservation laws of the Fermi surface enforce Fermi-liquid-like collisionless dynamics, apart from a pseudocontinuum of discrete modes. The Fermi surface coupled to a gauge field has been left open in that framework, since its emergent symmetry group is a non-Abelian extension.

In a series of papers, we have developed the QBE approach for the Ising-nematic critical Fermi surface, first in the collisionless regime \cite{ips-zero-mode, ips-kazi}, and subsequently including the collision integral and the nonequilibrium bosons \cite{ips-qbe-coll}. The analysis has revealed a long-lived zero sound, a particle-hole continuum, and an infinite family of discrete modes that proliferate for $\bq \rightarrow 0$ \cite{ips-qbe-coll}. In the present paper, we carry out the corresponding analysis for critical Fermi surfaces coupled to transverse gauge fields, considering both a single $U(1)$ gauge field and the $U(1)\times U(1)$ theory of Refs.~\cite{zou-chowdhury1, ips-nfl-u1}. Our main results are as follows. First, we take into account the transverse vertex on the entire Fermi surface, which supplies the factor of $\cos^2(\theta/2)$ in the generalised Landau-interaction function (GLF), and derive closed-form asymptotic expressions for its angular harmonics. We fix the overall normalisation of the GLF by the self-consistency of the Landau damping, which yields a value larger than those of Refs.~\cite{ips-kazi, ips-qbe-coll}. We derive its frequency dependence by projecting onto the Pauli-allowed window, which shows that the frequency prescription of Refs.~\cite{kim_qbe, ips-kazi, ips-qbe-coll} overestimates the collisional damping by factors of up to $7/3$. Second, we formulate the condition for a collective mode exactly as a self-consistency condition for the eigenvalues of a tight-binding chain in angular-momentum space, which allows us to separate the discrete modes from the truncation-dependent continuum. We characterise this continuum in both parity sectors as particle-hole-like states localised at two points of the Fermi surface, which oscillate in phase in the even sector and out of phase in the odd sector, and which decay at the full out-scattering rate. The discrete modes beyond the leading ones are overtones, with an increasing number of nodes in angular-momentum space. Third, we analyse both parity sectors and identify a discrete odd-parity shear mode. It also exists for the Ising-nematic critical Fermi surface, which corrects the conclusion of Ref.~\cite{ips-kazi}. The mode conditions derived there possess solutions at small momenta, and the truncation of the GLF is not a controlled approximation. Fourth, we derive the self-consistent (Hartree) transverse gauge field generated by the collective mode within the Keldysh formalism, which suppresses the transverse current and turns the shear mode into a current-free shear deformation. For spinons with two spin species, which correspond to an end point of the $U(1)\times U(1)$ fixed line, the spin-antisymmetric shear mode escapes this suppression and carries a transverse spin current. The analogous self-consistent order parameter of the Ising-nematic problem, omitted in earlier work, makes its collective modes anisotropic. Fifth, we show that the $F_0$ model of the $U(1)\times U(1)$ theory is identical at all points of its RG fixed line, whereas the discrete modes distinguish these points. Towards the end point of the line, fewer discrete modes are bound, and the shear mode ceases to exist at large momenta. Sixth, we derive the Coulomb Hartree term for charged fermions and show that the plasmon retains the $\sqrt{\bq}$ dispersion, with a damping ratio vanishing as $|\bq|^{1/6}$, whereas the $F_0$ model predicts a strongly damped mode dispersing as $|\bq|^{3/5}$. Finally, we derive the GLF at nonzero temperature and show that the forward-scattering divergence due to static thermal fluctuations cancels in the QBE, while it removes the particle-hole continuum and drives the crossover to a hydrodynamic regime controlled by the transport rate $\propto T^{4/3}$.

The paper is organised as follows. In Sec.~\ref{secmodel}, we introduce the two models and derive the transverse vertex. Sec.~\ref{secqbe} is devoted to the QBE and to the asymptotic properties of the GLF. In Sec.~\ref{secsol}, we analyse the collective modes of the single-$U(1)$ model, compare them with those of the Ising-nematic critical Fermi surface, and include the self-consistent gauge field and order parameter. The collective modes of the $U(1)\times U(1)$ model are analysed in Sec.~\ref{secu1u1}. Sec.~\ref{secplasmon} deals with the plasmon in the presence of the Coulomb interaction, and Sec.~\ref{secT} with nonzero temperatures. We conclude with a summary and an outlook in Sec.~\ref{secsum}. The intermediate steps of the derivations and the details of the numerics are relegated to the appendices.

\section{Models}
\label{secmodel}

We consider a Fermi surface coupled to a single $U(1)$ gauge field and the $U(1)\times U(1)$ gauge theory with two fermion species.

\subsection{Fermi surface coupled to a single $U(1)$ gauge field}
\label{secmodelu1}

We consider spinless fermions with a circular Fermi surface of radius $k_F$ in two spatial dimensions, minimally coupled to an emergent $U(1)$ gauge field. In the Coulomb gauge, $\nabla \cdot \mathbf a = 0$, the temporal component and the longitudinal part of the spatial component are screened, and only the transverse spatial component remains gapless and couples to the low-energy fermions \cite{SSLee, metlsach1, kim_qbe}. In the patch construction, the fermions $\psi_{+}$ and $\psi_{-}$ reside on two antipodal patches with parallel tangents, and the effective Euclidean action for a Fermi surface coupled to a transverse $U(1)$ gauge field \cite{SSLee, metlsach1, ips-nfl-u1} reads
\begin{align}
\label{eqactu1}
S_{U(1)} = \sum_{s=\pm} \int_{k} \psi_s^\dagger (k)
\left( -i \,k_0 + s\, v_F \,k_\perp + \frac{k_\parallel^2}{2\,m} \right) \psi_s (k)
+ \frac{1}{2} \int_{k} k_\parallel^2 \, a(-k)\, a(k)
+ e \sum_{s=\pm} s \int_{k} \int_q a(q) \, \psi_s^\dagger (k+q) \, \psi_s(k) \,.
\end{align}
Here, $k \equiv (k_0, k_\perp, k_\parallel)$, $\int_k \equiv \int \frac{dk_0 \, dk_\perp \, dk_\parallel}{(2\,\pi)^3}$, $k_\perp$ ($k_\parallel$) is the momentum component perpendicular (tangential) to the Fermi surface at the patch, $m = k_F/v_F$, and $a$ is the component of the transverse gauge field along the local Fermi velocity. The coupling $e$ includes a factor of $v_F$ arising from the current vertex. The terms $(k_0^2 + k_\perp^2)\, a(-k)\, a(k)$ have been dropped, as they are irrelevant under the scaling $[k_0] = [k_\perp] = 2\,[k_\parallel] = 1$ \cite{Lee-Dalid, ips-uv-ir1}.

Eq.~\eqref{eqactu1} differs from the patch theory of the Ising-nematic QCP \cite{metlsach1, ips-qbe-coll} only through the factor of $s$ in the coupling. The gauge field couples to the current, and the fermions on the two antipodal patches have opposite velocities. As a result, the Yukawa couplings of the two patches have opposite signs, while they are equal for the Ising-nematic order parameter \cite{SSLee, metlsach1}. Two further differences have important physical consequences. Gauge invariance forbids a mass term for $a$. Hence, the critical Fermi surface describes an entire phase rather than a fine-tuned QCP. Moreover, the gauge field couples to the conserved current at all energy scales, while the $d$-wave density to which the Ising-nematic order parameter couples is conserved only within the low-energy patch theory \cite{metlsach1}.

Since the one-loop self-energies depend only on the square of the coupling, they are identical to those of the Ising-nematic problem \cite{metlsach1, Lee-Dalid, ips-qbe-coll}. The Landau-damped propagator of the gauge field and the retarded fermion self-energy are given by
\begin{align}
\label{eqDsigma}
D^R(\omega, \bq) = - \, \frac{1}{q_\parallel^2 - i \, \chi\, \omega/|q_\parallel|}\,, \quad
\chi = \frac{e^2 \, N_0}{v_F} = \frac{e^2 \, m}{2\,\pi \, v_F}\,, \quad
\Sigma^R(\omega) = - \,\frac{ e^{2} \left[ \sqrt 3 \,\text{sgn}(\omega) + i \right] |\omega|^{2/3} }
{ 4 \sqrt 3\, \pi \, v_F \, \chi^{1/3} } \,,
\end{align}
where $N_0 = m/(2\,\pi)$ is the density-of-states (DOS) at the Fermi level. Each patch contributes $e^2 m\, |\omega|/(4\,\pi\, v_F\, |q_\parallel|)$ to the Landau damping, and the same value of $\chi$ follows from the kinetic equation of the free fermions in Appendix~\ref{apphartree}. The self-energy is obtained by analytic continuation of $\Sigma(i\omega) = -\, i\, \text{sgn}(\omega)\, e^2 |\omega|^{2/3}/(2 \sqrt 3\, \pi\, v_F \,\chi^{1/3})$ \cite{metlsach1}.
The fermion self-energy satisfies $|\text{Im}\,\Sigma^R| \propto |\omega|^{2/3} \gg |\omega|$ for $\omega \rightarrow 0$. Hence, there are no Landau quasiparticles, although the Fermi surface remains sharp \cite{SSLee, metlsach1, Lee-Dalid}.

The QBE requires the coupling between fermions at arbitrary points of the Fermi surface, which is not contained in the patch action. In global momentum coordinates, the minimal coupling to the transverse gauge field reads
\begin{align}
\label{eqglobal}
S_{\rm int} = \frac{e}{k_F} \int_k \int_q
\left[ \left( \bk + \frac{\bq}{2} \right) \cdot \ba(q) \right] \psi^\dagger(k+q) \, \psi(k) \,,
\quad \bq \cdot \ba(q) = 0 \,,
\end{align}
which reduces to the interaction term of Eq.~\eqref{eqactu1} close to the patches at $\pm\, k_F \,\hat{\mathbf n}$. Consider a fermion scattering from $\bp'$ to $\bp$ on the Fermi surface, with $\theta \equiv \theta_{\bp \bp'}$ denoting the angle between $\bp$ and $\bp'$. The vector $\bp + \bp'$ has magnitude $2\, k_F \cos(\theta/2)$ and is perpendicular to the exchanged momentum $\bp - \bp'$. It therefore lies along the transverse polarisation $\hat{\mathbf e}_T (\bp - \bp')$, and the vertex is
\begin{align}
\label{eqvertex}
g(\theta) = \frac{e}{2\,k_F} \left( \bp + \bp' \right) \cdot \hat{\mathbf e}_T (\bp - \bp')
= e \cos (\theta /2) \,.
\end{align}
It equals $e$ for forward scattering and vanishes for backscattering. The same factor appears in the collision kernel of the transport theory for spinon Fermi surfaces \cite{nave2007transport}. For the Ising-nematic problem, the corresponding vertex has been approximated by a constant \cite{ips-zero-mode, ips-kazi, ips-qbe-coll}. In contrast, Eq.~\eqref{eqvertex} follows exactly from the geometry of a circular Fermi surface, and it is the only place where the global structure of the gauge coupling enters the QBE.

\subsection{Fermi surfaces coupled to two $U(1)$ gauge fields}
\label{secmodelu1u1}

The second model consists of two species of fermions, $\psi_{1}$ and $\psi_{2}$, coupled to two gauge fields, $a_c$ and $a_s$. It arises in the $U(1)\times U(1)$ gauge theory of the deconfined Mott transition and the deconfined metal-metal transition \cite{zou-chowdhury1, zou-chowdhury2}. Both species carry the charge $-\,e_c$ under $a_c$, while they carry opposite charges, $(-1)^j \,e_s$, under $a_s$. In the patch construction, the action \cite{zou-chowdhury1, ips-nfl-u1} reads
\begin{align}
\label{eqactu1u1}
S_{U(1)\times U(1)} = & \sum_{j=1,2} \sum_{s=\pm} \int_{k} \psi_{j,s}^\dagger (k)
\left( -i \,k_0 + s\, v_F \,k_\perp + \frac{k_\parallel^2}{2\,m} \right) \psi_{j,s} (k)
+ \frac{1}{2} \sum_{\varsigma = c, s} \int_{k} k_\parallel^2 \, a_\varsigma(-k)\, a_\varsigma(k)
\nn & + \sum_{j=1,2} \sum_{s=\pm} s \int_{k} \int_q
\left[ (-1)^j \, e_s \, a_s(q) - e_c \, a_c(q) \right]
\psi_{j,s}^\dagger (k+q) \, \psi_{j,s}(k) \,.
\end{align}
The action is invariant under $\psi_1 \leftrightarrow \psi_2$ together with $a_s \rightarrow -\, a_s$, which ensures that both species have identical self-energies \cite{zou-chowdhury1}. Since both species Landau-damp each gauge field, the damping coefficients are $\chi_\varsigma = 2\, e_\varsigma^2\, N_0 / v_F = e_\varsigma^2\, m / (\pi \,v_F)$. Within the dimensional-regularisation scheme, the RG flow of this theory has a stable line of fixed points, characterised by a fixed value of $\tilde e_c + \tilde e_s$, where $\tilde e_\varsigma \propto e_\varsigma^{4/3}$ in two dimensions \cite{ips-nfl-u1, zou-chowdhury1}. The fixed line survives two-loop corrections, while three-loop Aslamazov--Larkin diagrams are expected to lift it \cite{ips-nfl-u1}.

\section{Quantum Boltzmann equation with a transverse gauge field}
\label{secqbe}

We formulate the QBE in the presence of the transverse gauge field(s) and derive the asymptotic angular harmonics of the generalised Landau-interaction function.

\subsection{Generalised distribution function and the kinetic equation}
\label{secgdf}

We follow the nonequilibrium Green's function approach of Refs.~\cite{prange, kim_qbe}, which has been applied to the Ising-nematic critical Fermi surface in Refs.~\cite{ips-zero-mode, ips-kazi, ips-qbe-coll}. Since the fermion self-energy depends only on the frequency, the spectral function is sharply peaked as a function of $\xi_\bk = v_F (|\bk| - k_F)$, even though it is broad as a function of $\omega$. This allows us to define the generalised distribution function (GDF) through
\begin{align}
\label{eqgdf}
\int \frac{d \xi_\bk}{2\,\pi} \, G^<(\omega, \xi_\bk, \theta_\bk; \Omega, \bq) = i \, f(\omega, \theta_\bk; \Omega, \bq) \,,
\end{align}
where $(\Omega, \bq)$ is conjugate to the centre-of-mass coordinates. The physical displacement of the Fermi surface along the direction $\theta$ is $u(\theta) = \int \frac{d\omega}{2\,\pi} \, \delta f(\omega, \theta; \Omega, \bq)$, where $\delta f$ is the deviation of the GDF from its equilibrium value, $f_0(\omega) = \Theta(-\omega)$, at zero temperature. Linearising the Dyson equation for $G^<$ and integrating over $\xi_\bk$ and $\omega$, we obtain the QBE \cite{kim_qbe, ips-qbe-coll}
\begin{align}
\label{eqqbe}
\left( \bOmega - \bbq \cos\theta \right) u(\theta)
+ \int_0^{2\,\pi} \frac{d\tilde\theta}{2\,\pi}
\left[ u(\theta) - u(\tilde\theta) \right] F_{\rm g} (\theta - \tilde\theta, \bOmega) = 0 \,,
\quad \bOmega = \frac{\Omega}{v_F\, k_F} \,, \quad \bbq = \frac{|\bq|}{k_F} \,,
\end{align}
where $\theta$ is measured from $\bq$. The term proportional to $u(\theta)$ inside the integral arises from the real part of the self-energy and from the collision-induced decay out of the direction $\theta$, while the term proportional to $u(\tilde\theta)$ arises from the generalised Landau interaction and from the scattering into the direction $\theta$ \cite{kim_qbe}. Their difference cancels the singular contributions of small-angle scattering for smooth deformations, which is why $u(\theta)$ obeys a well-defined kinetic equation in the absence of quasiparticles \cite{kim_qbe, nave2007transport}.

The only change compared with the Ising-nematic problem is that every exchange of a gauge boson carries the vertex of Eq.~\eqref{eqvertex}. As shown in Appendix~\ref{appvertex}, the GLF then takes the form
\begin{align}
\label{eqglf}
& F_{\rm g} (\theta, \bOmega) = \cos^2 (\theta/2) \, F(\theta, a) \,, \quad
F(\theta, a) = 4 \, s \left[ \tan^{-1} b - \frac{\ln \!\left( 1 + b^2 \right)}{2\, b}
+ i \left( \frac{\ln \!\left( 1 + b^2 \right)}{2} - 1 + \frac{\tan^{-1} b}{b} \right) \right] , \nn &
s = |\sin(\theta/2)| \,, \quad b = \frac{a}{s^3} \,,
\end{align}
where $a = \alpha\, \bOmega$ and $\alpha = e^2 / (16\,\pi\, v_F \,k_F)$ is the analogue of the fine-structure constant. $F(\theta, a)$ is the GLF of the Ising-nematic problem, obtained from the propagator of Eq.~\eqref{eqDsigma} evaluated at the chord length $|\bp - \bp'| = 2\, k_F\, s$. Its frequency dependence follows from projecting the kinetic equation onto the window $|\omega| < |\Omega|/2$, to which the Pauli principle restricts the GDF at $T = 0$ (Appendix~\ref{appvertex}). Refs.~\cite{kim_qbe, ips-kazi, ips-qbe-coll} have instead evaluated the frequency integrals at the edges of this window, which reproduces the real part of the GLF for $b \ll 1$, but overestimates the collision-induced damping (cf. Appendix~\ref{appvertex}). The overall prefactor of Eq.~\eqref{eqglf} equals $4\, N_0\, e^2/(\chi\, v_F) = 4$. This value is fixed by the self-consistency of the Landau damping, and it is independent of the coupling. The derivation in Appendix~\ref{appvertex} shows that it is consistent with the self-energy of Eq.~\eqref{eqDsigma}, and that the GLFs of Refs.~\cite{ips-kazi, ips-qbe-coll} are smaller by factors of $2\,\pi$ and $4\,\pi$, respectively. Its real part, $F^R$, arises from the generalised Landau interaction, and its imaginary part, $F^I$, arises from the collision integral. Following Ref.~\cite{ips-qbe-coll}, $F_{\rm g}$ is evaluated at the real part of $\bOmega$. For the $U(1)\times U(1)$ model, each species exchanges both gauge fields, and the doubled damping coefficients halve the prefactor of each term, which leads to
\begin{align}
\label{eqglfu1u1}
F_{\rm g} (\theta, \bOmega) = \frac{\cos^2 (\theta/2)}{2}
\left[ F(\theta, \alpha_c \, \bOmega) + F(\theta, \alpha_s\, \bOmega) \right] , \quad
\alpha_\varsigma = \frac{e_\varsigma^2}{8\,\pi\, v_F\, k_F} \,.
\end{align}
The Fock-type exchange does not mix the two species. Hence, the two species obey identical and decoupled QBEs at this order.

The equilibrium assumption for the bosons can be relaxed exactly as in the Ising-nematic case \cite{ips-qbe-coll}. The correction to the collision integral from the fluctuations of the boson distribution, $\delta n$, is proportional to $\left[ f_0(\omega + \nu) + f_0(\omega - \nu) - 2 \, f_0(\omega) \right]$, which is odd in $\omega$ for every angle-dependent prefactor. It therefore vanishes on integration over $\omega$, and Eq.~\eqref{eqqbe} remains unchanged at $T=0$ when the gauge bosons are driven out of equilibrium. Eq.~\eqref{eqqbe} contains only the exchange (Fock) processes, as in Refs.~\cite{kim_qbe, ips-zero-mode, ips-kazi, ips-qbe-coll}. The self-consistent (Hartree) gauge field is analysed separately in Sec.~\ref{sechartree}.

\subsection{Angular-momentum harmonics of the generalised Landau-interaction function}
\label{secharm}

\begin{figure}[t]
\centering
\includegraphics[width=0.98\textwidth]{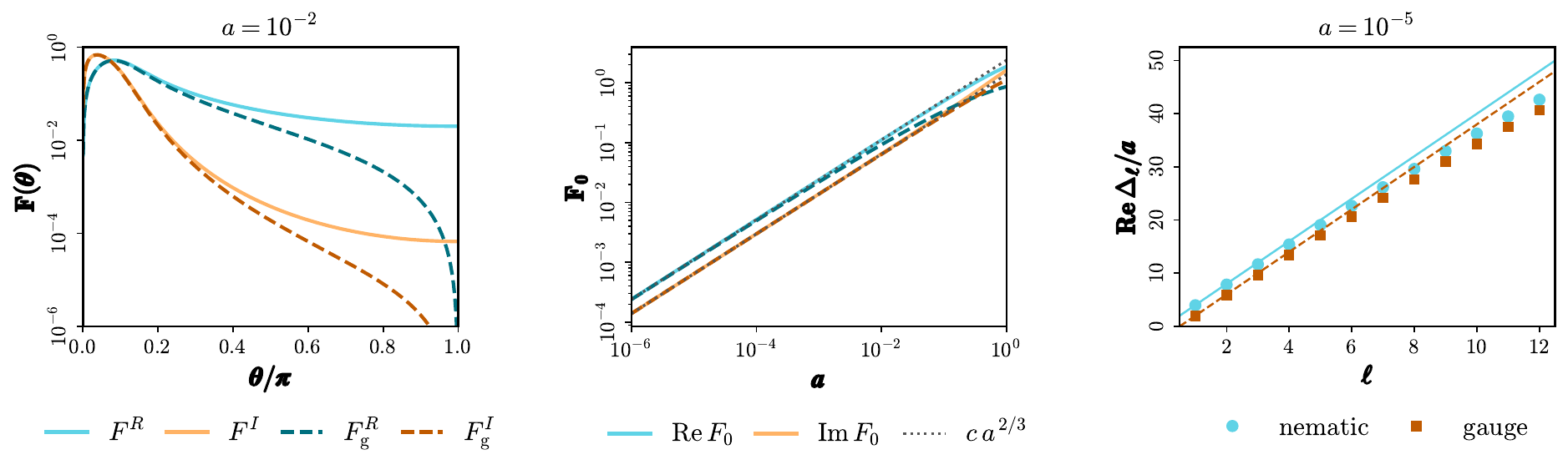}
\caption{Single-$U(1)$ model: generalised Landau-interaction function (dashed), compared with that of the Ising-nematic problem (solid). Left: angular dependence of the real and imaginary parts. Middle: $\ell=0$ harmonic versus $a$, together with the asymptotic form of Eq.~\eqref{eqF0asym} (dotted). Right: on-site terms $\text{Re}\,\Delta_\ell$ (symbols), compared with Eq.~\eqref{eqDelta} (lines).\label{figglf}}
\end{figure}

We decompose the GLF as $F_{\rm g}(\theta) = F_0 + 2\sum_{\ell \geq 1} F_\ell \cos(\ell \,\theta)$. Since $\cos^2(\theta/2) = [1 + \cos\theta]/2$, the harmonics of the gauge GLF follow from those of the nematic one through
\begin{align}
\label{eqharm}
F^{\rm g}_\ell = \frac{F_\ell}{2} + \frac{F_{\ell - 1} + F_{\ell + 1}}{4} \,, \quad F_{-1} \equiv F_1 \,.
\end{align}
The quantities that enter the kinetic equation are the differences $\Delta_\ell \equiv F_0 - F_\ell$. The GLF is sharply peaked within the angular scale $\theta_c \sim a^{1/3}$, which defines the crossover angular momentum $\ell_c \sim a^{-1/3}$ separating the smooth ($\ell \ll \ell_c$) and the rough ($\ell \gg \ell_c$) deformations \cite{kim_qbe, ips-zero-mode}. For $a \ll 1$, the following asymptotic forms hold for both the nematic and the gauge GLFs:
\begin{align}
\label{eqF0asym}
F_0 \simeq c \; a^{2/3} \,, \quad
c = c_R + i \, c_I = \frac{12}{5} + \frac{12\, i}{5\sqrt 3} \simeq 2.400 + 1.386 \, i \,.
\end{align}
Since $F_0$ is dominated by $\theta \lesssim \theta_c$, where $\cos^2(\theta/2) \simeq 1$, Eq.~\eqref{eqF0asym} holds for both kernels, and the two differ only at order $a$, with $F^{\rm g}_0 - F_0 \simeq - \, 2\, a$. Eq.~\eqref{eqF0asym} coincides with $- \,(6/5)\, \Sigma^R(|\Omega|)/(v_F\, k_F)$, the average of the out-scattering coefficient $-[\Sigma^R(\omega + \Omega/2) - \Sigma^A(\omega - \Omega/2)]$ over the Pauli window, which provides an independent check of both the normalisation and the frequency projection (cf. Appendix~\ref{appvertex}). For the smooth channels, $1 \leq \ell \ll \ell_c$, we find
\begin{align}
\label{eqDelta}
\Delta^{\rm nem}_\ell \simeq 4\, a \,\ell + i\, c_\Delta\, \ell^2 \, a^{4/3} \,, \quad
\Delta^{\rm g}_\ell \simeq 2\, a \left( 2\,\ell - 1 \right) + i\, c_\Delta\, \ell^2 \, a^{4/3} \,, \quad
c_\Delta = \frac{12}{7 \sqrt 3} \simeq 0.990 \,.
\end{align}
The real parts arise from $\theta \gg \theta_c$, where $F^R \simeq 2\, a / \sin^2(\theta/2)$, together with $\int_0^{2\pi} \frac{d\theta}{2\pi} \, \frac{1 - \cos(\ell\theta)}{\sin^2(\theta/2)} = 2\,\ell$. The transverse factor replaces $\sin^{-2}(\theta/2)$ by $\cot^2(\theta/2)$, which reduces $\Delta^R_\ell$ by $2\, a$ and halves it in the $\ell = 1$ channel. The imaginary parts are dominated by $\theta \sim \theta_c$ and are therefore insensitive to the transverse factor. They follow from the $\theta^2$-moment of $\text{Im}\, D^R$ weighted with the triangular frequency window of Appendix~\ref{appvertex}, which gives $\frac{4}{3}\int_0^{|\Omega|} d\nu\, \nu^{1/3} (1 - \nu/|\Omega|) = \frac{3}{7}\, |\Omega|^{4/3}$. Thus, the collision-induced damping of the smooth channels is parametrically weaker than $F_0^I \propto a^{2/3}$, which reflects the forward-scattering cancellation in the collision integral \cite{kim_qbe, nave2007transport}. For the rough channels, $\ell \gg \ell_c$, the term $F_\ell$ averages out and $\Delta_\ell \rightarrow F_0$. Fig.~\ref{figglf} confirms these asymptotic forms. The GLF of the $U(1)\times U(1)$ model obeys the same forms with the couplings discussed in Sec.~\ref{secu1u1}, and its harmonics behave similarly.

\section{Collective modes of the single-$U(1)$ model}
\label{secsol}

We solve Eq.~\eqref{eqqbe} for the single-$U(1)$ model and compare the results with those of the Ising-nematic problem, obtained from the same equation with $F_{\rm g}$ replaced by $F$. We also include the $U(1)\times U(1)$ model at the end point $\varphi = 0$ of its fixed line [cf. Eq.~\eqref{eqphi}], which deviates most from the single-$U(1)$ model. Where its results turn out to be similar, we state so without illustrating them. For the numerics, we use $\alpha = 0.0325$, for which $4\,\pi\,\alpha \simeq 0.408$. With this value, the on-site energies of the smooth channels, which control the $\bbq \rightarrow 0$ limit (cf. Sec.~\ref{secfl}), coincide with those of the numerics of Ref.~\cite{ips-qbe-coll}. The Ising-nematic results presented below are obtained with the GLF derived in Appendix~\ref{appvertex}, and they supersede those of Refs.~\cite{ips-kazi, ips-qbe-coll}, which contain two errors. First, the prefactor of the GLF has been too small by the factor $4\,\pi$ in the numerics of Ref.~\cite{ips-qbe-coll}. At fixed $4\,\pi\,\alpha$, this leaves $\text{Re}\,\Delta_\ell$ of the smooth channels, and hence the $\bbq \rightarrow 0$ velocities of all discrete modes, unchanged. However, it underestimates $F_0 \propto a^{2/3}$ by the factor $(4\,\pi)^{1/3} \simeq 2.3$ and overestimates $\text{Im}\,\Delta_\ell \propto a^{4/3}$ by the same factor, and it shifts the crossover angular momentum, $\ell_c \sim a^{-1/3}$. Second, the frequency prescription of Refs.~\cite{kim_qbe, ips-kazi, ips-qbe-coll} overestimates the collision-induced damping (cf. Appendix~\ref{appvertex}). Combined, the damping coefficient of the Ising-nematic zero sound decreases from $0.090$ to $0.017$, and its frequency at $\bbq = 0.01$ changes from $(8.353 - 0.195\, i) \times 10^{-3}$ to $(8.307 - 0.036\, i)\times 10^{-3}$. The crossover momentum of the $F_0$ model, $\bbq_* = |c|^3 \alpha^2$, changes from $3.4 \times 10^{-3}$ to $0.022$, and its limiting damping ratio from $0.92$ to $0.58$. The qualitative conclusions of Ref.~\cite{ips-qbe-coll}, namely the long-lived zero sound with a damping ratio vanishing as $\bbq^{1/3}$ and the proliferation of discrete modes for $\bbq \rightarrow 0$, remain valid, while all damping rates are reduced by about a factor of $5$.

\subsection{Zero-angular-momentum channel: the $F_0$ model}
\label{secf0}

\begin{figure}[t]
\centering
\includegraphics[width=0.7\textwidth]{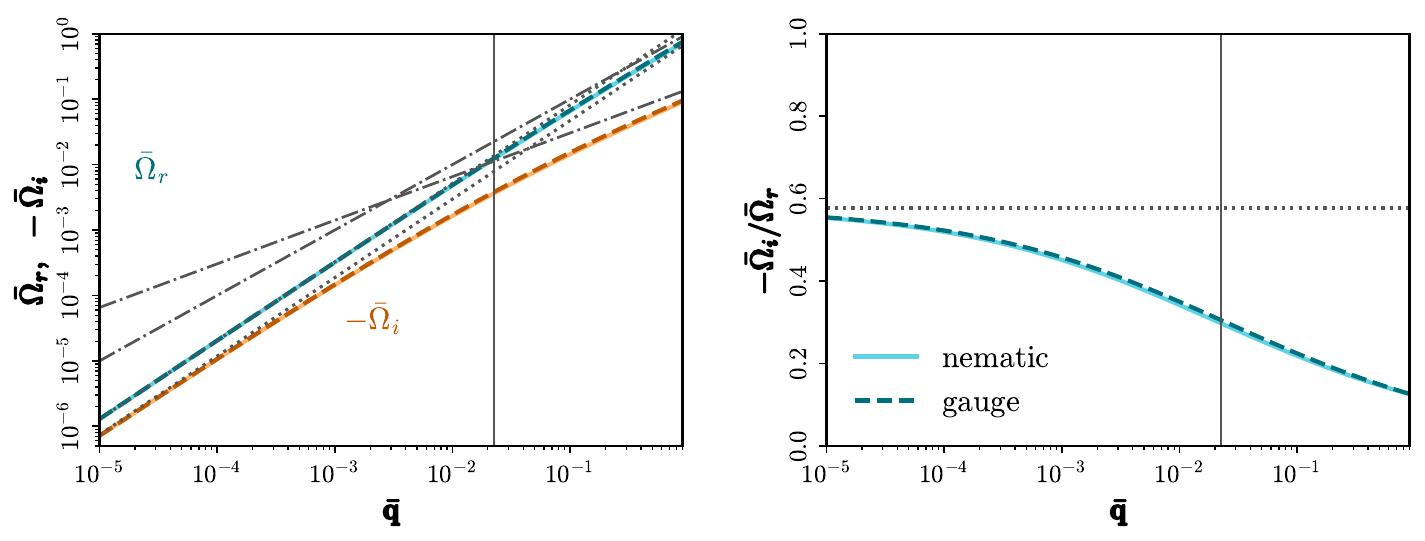}
\caption{Single-$U(1)$ model: zero sound within the $F_0$ model (dashed), compared with the Ising-nematic case (solid). Left: real and imaginary parts of $\bOmega$ versus $\bbq$, together with the asymptotic forms of Eq.~\eqref{eqf0asym} for $\bbq \ll \bbq_*$ (dotted) and $\bbq \gg \bbq_*$ (dash-dotted). Right: damping ratio, with $1/\sqrt 3$ indicated by the dotted line. The vertical lines mark $\bbq_*$.\label{figf0}}
\end{figure}

We first retain only $F_0$, which defines the $F_0$ model \cite{ips-qbe-coll}. Eq.~\eqref{eqqbe} then reduces to the self-consistency condition
\begin{align}
\label{eqf0}
\bOmega = \sqrt{\bbq^2 + F_0^2} - F_0 \,, \quad F_0 \equiv F_0 (\alpha\, \bOmega_r) \,,
\end{align}
which we solve exactly for the real part, $\bOmega_r$, followed by the imaginary part, $\bOmega_i$. Since $F_0$ is identical for the two problems to leading order in $a$ [cf. Eq.~\eqref{eqF0asym}], the $F_0$ model hardly distinguishes the gauge field from the Ising-nematic order parameter. Fig.~\ref{figf0} shows that the two problems differ by less than $4\%$, owing to the correction $F^{\rm g}_0 - F_0 \simeq -\,2\,a$. The $F_0$ model of the $U(1)\times U(1)$ model at $\varphi = 0$ turns out to be similar, as it differs from that of the single-$U(1)$ model by less than $3\%$ (cf. Sec.~\ref{secu1u1}). The asymptotic form of Eq.~\eqref{eqF0asym} yields closed-form expressions in the two limits separated by the crossover momentum $\bbq_* = |c|^3 \alpha^2$:
\begin{align}
\label{eqf0asym}
\bOmega_r \simeq \left( \frac{c_R \, \bbq^2}{2\, |c|^2 \,\alpha^{2/3}} \right)^{3/5} , \quad
\frac{\bOmega_i}{\bOmega_r} \simeq - \, \frac{c_I}{c_R} = - \, \frac{1}{\sqrt 3} \text{ for } \bbq \ll \bbq_* \,; \quad
\bOmega_r \simeq \bbq \,, \quad \bOmega_i \simeq - \, c_I \, \alpha^{2/3} \, \bbq^{2/3} \text{ for } \bbq \gg \bbq_* \,.
\end{align}
The real part crosses over from $\bbq^{6/5}$ to $\bbq$, in agreement with Ref.~\cite{ips-qbe-coll}. The ratio $|\bOmega_i/\bOmega_r|$ approaches the universal value $1/\sqrt 3 \simeq 0.58$ for $\bbq \rightarrow 0$, instead of the value $2^{2/3}/\sqrt 3 \simeq 0.92$ obtained with the frequency prescription of Ref.~\cite{ips-qbe-coll}, and decays as $\bbq^{-1/3}$ for $\bbq \gg \bbq_*$. Within the $F_0$ model, the zero sound is therefore strongly damped at the lowest momenta. As shown in Sec.~\ref{secfl}, this conclusion is reversed once the higher harmonics are included.

\subsection{Generic angular-momentum channels: the $F_\ell$ model}
\label{secfl}

We now retain all harmonics of the GLF. Since $F_{\rm g}(\theta)$ is even in $\theta$, the even-parity deformations, $u(\theta) = u_0 + 2 \sum_{\ell \geq 1} u_\ell \cos(\ell\, \theta)$, and the odd-parity ones, $u(\theta) = 2 \sum_{\ell \geq 1} u_\ell \sin(\ell\, \theta)$, decouple \cite{Khoo_2019, ips-kazi}. Eq.~\eqref{eqqbe} then turns into
\begin{align}
\label{eqchain}
\bOmega\, u_0 - \bbq \, u_1 = 0 \,, \quad
\left( \bOmega + \Delta_\ell \right) u_\ell - \frac{\bbq}{2} \left( u_{\ell - 1} + u_{\ell + 1} \right) = 0
\quad \text{for } \ell \geq 1 \,,
\end{align}
where $u_0 \equiv 0$ in the odd sector. These equations describe a tight-binding chain in angular-momentum space, with the hopping amplitude $\bbq/2$ and the on-site energies $\Delta_\ell(\bOmega_r)$ \cite{kim_qbe, Khoo_2019, else}. The rescaling $u_0 \rightarrow u_0/\sqrt 2$ symmetrises the boundary hopping of the even sector. The on-site energies are real in the collisionless limit, while their imaginary parts encode the collision-induced damping. According to Eq.~\eqref{eqDelta}, $\Delta_\ell$ is small for the smooth channels and approaches $F_0$ for the rough channels. The chain therefore contains a potential well of depth $F_0$ and width $\ell_c \sim a^{-1/3}$ at its end, which can bind discrete states, while the rough channels form a band. The band of the uniform chain, $|\bOmega + F_0| \leq \bbq$, represents the particle-hole continuum \cite{ips-kazi}.

Truncating the chain at $\ell = N - 1$, we write Eq.~\eqref{eqchain} as $M(\bOmega, \bbq)\, U = 0$, with $U = (u_0, u_1, \ldots, u_{N-1})^T$ \cite{ips-qbe-coll}. Since the GLF is evaluated at $\bOmega_r$, the matrix has the structure $M(\bOmega, \bbq) = \bOmega \,\mathbb{I} + B(\bOmega_r, \bbq)$, where $B$ contains the hopping amplitudes and the on-site energies. A collective mode therefore exists whenever an eigenvalue $\mu_j$ of $B$ satisfies
\begin{align}
\label{eqselfcon}
\bOmega_r = - \,\text{Re}\left[ \mu_j(\bOmega_r, \bbq) \right] , \quad
\bOmega_i = - \,\text{Im} \left[ \mu_j (\bOmega_r, \bbq) \right] .
\end{align}
This reduces the search for zeros of $\det M$ in the complex $\bOmega$ plane, performed in Ref.~\cite{ips-qbe-coll}, to one-dimensional root-finding problems for the individual eigenvalue branches. The truncated chain yields a set of roots in the continuum, whose number grows with $N$ and whose positions move as $N$ is changed. In contrast, the bound states of the well are independent of $N$ once $N \gg \ell_c$. We identify the discrete collective modes as the roots that coincide, to a relative accuracy of $10^{-6}$, for $N = 80$ and $N = 120$. At $\bbq = 0.01$, we have verified that these modes remain unchanged up to $N = 240$, and that removing the cut-off of the GLF in the last rows of $M$, which has been employed in Ref.~\cite{ips-qbe-coll}, does not affect them.

\begin{figure}[t]
\centering
\includegraphics[width=0.7 \textwidth]{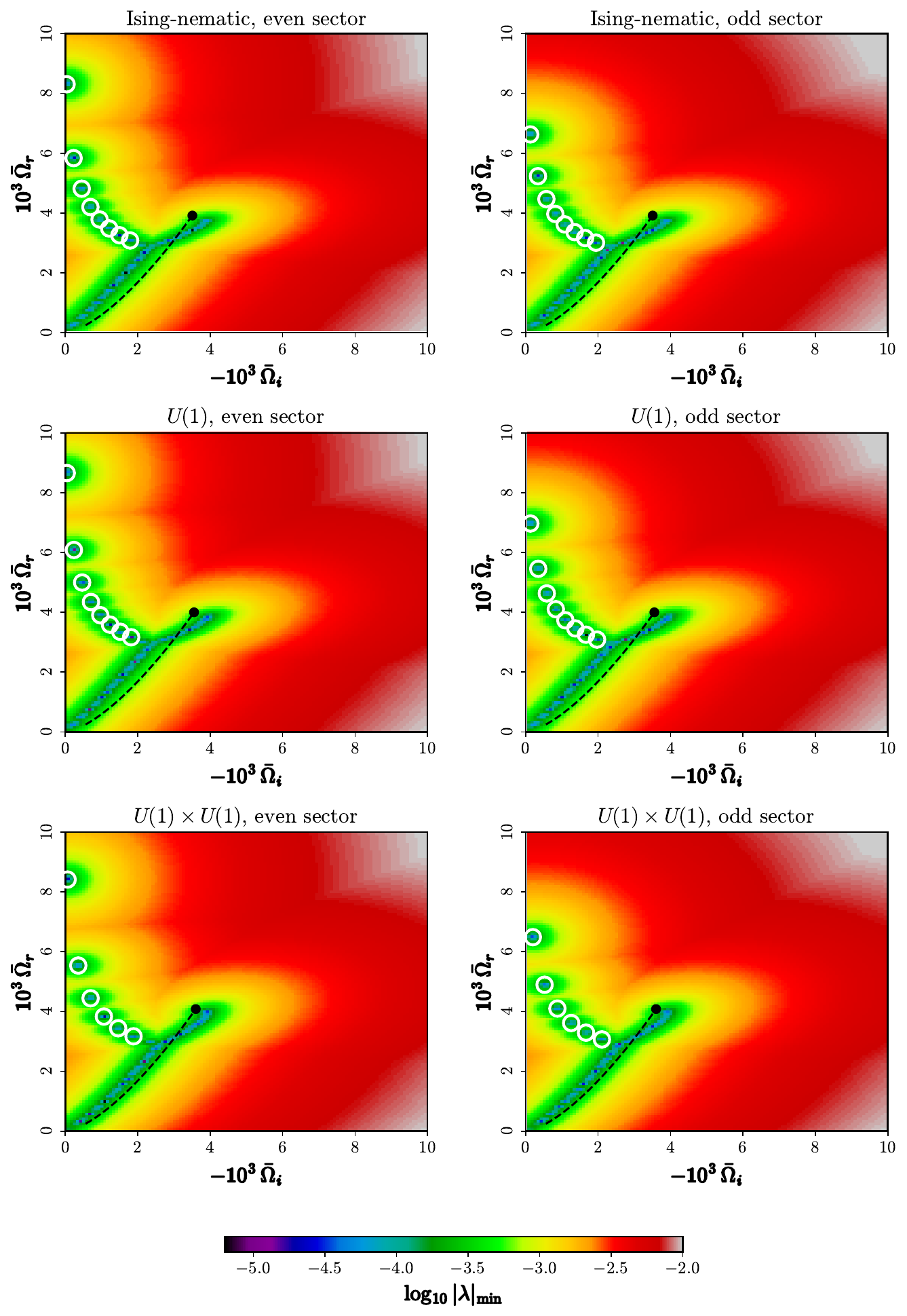}
\caption{Ising-nematic (top), single-$U(1)$ (middle), and $U(1)\times U(1)$ models at $\varphi = 0$ (bottom), $\bbq = 0.01$, $N = 80$: $\log_{10}$ of the smallest $|$eigenvalue$|$ of $M$ in the complex $\bOmega$ plane, in the even (left) and odd (right) sectors. Circles mark the discrete modes obtained from Eq.~\eqref{eqselfcon}, and dashed lines mark the damped continuum, $-\bOmega_i = \text{Im}\,F_0(\alpha\,\bOmega_r)$, up to its edge (dots).\label{figland}}
\end{figure}

\subsubsection{Particle-hole-like excitations}

\begin{figure}[t]
\centering
\includegraphics[width=0.98\textwidth]{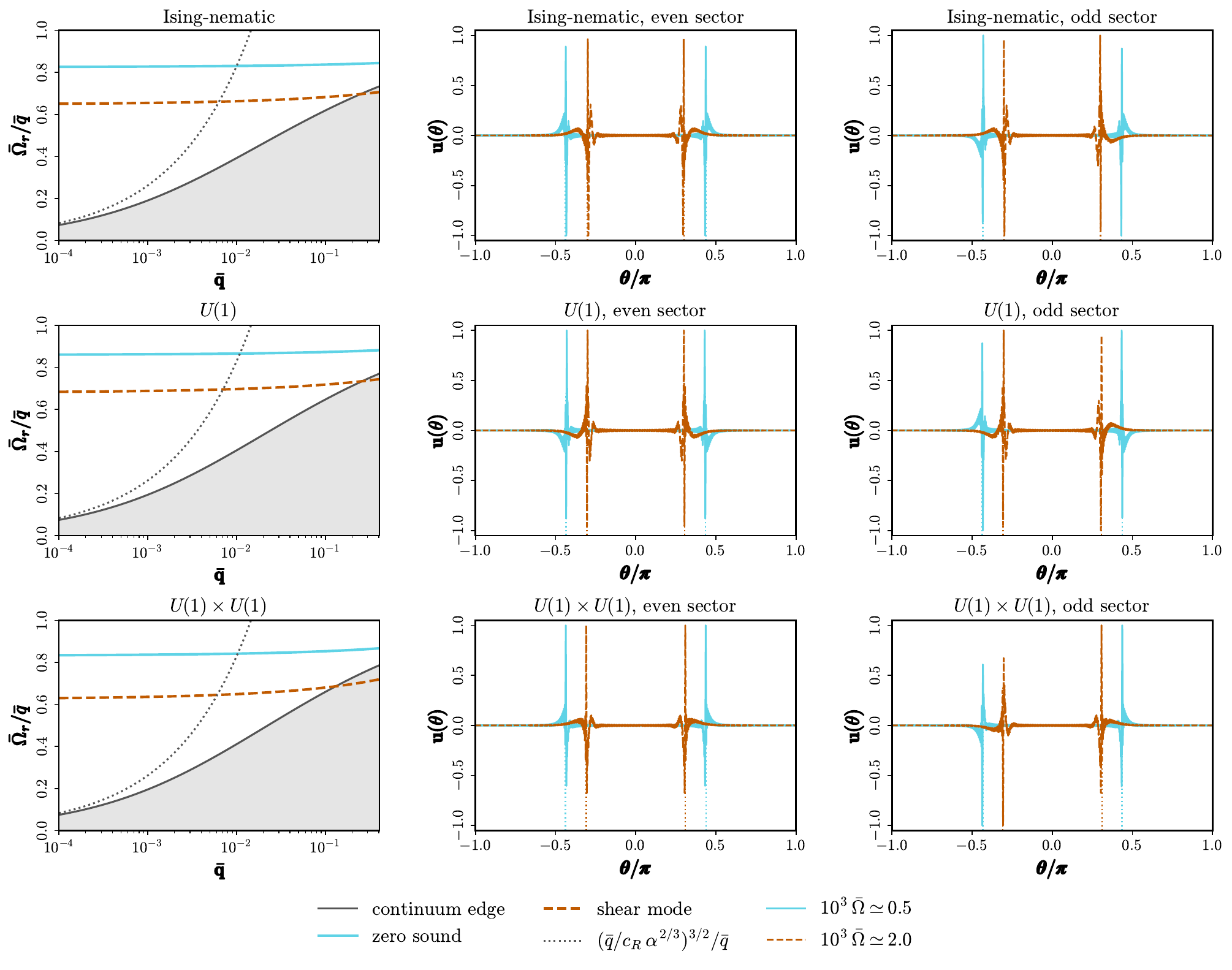}
\caption{Ising-nematic (top), single-$U(1)$ (middle), and $U(1)\times U(1)$ models at $\varphi = 0$ [cf. Eq.~\eqref{eqphi}] (bottom), collisionless limit: Left: edge of the particle-hole continuum (shaded), $\bOmega_r + \text{Re}\,F_0(\alpha\,\bOmega_r) = \bbq$, its asymptotic form for $\bbq \ll \bbq_*$ (dotted), and the zero sound and shear mode. Middle and right: continuum eigenstates for $\bbq = 0.01$ and $N = 400$, normalised to unit maximum. Vertical dotted lines mark $\pm\,\theta_0$.\label{figph}}
\end{figure}

For real $\bOmega$ within the band, $\bOmega + F_0 < \bbq$, the chain of Eq.~\eqref{eqchain} has extended eigenstates. In the rough channels, they behave as $u_\ell \propto \cos(\ell\,\theta_0 + \gamma)$, with $\cos\theta_0 = (\bOmega + F_0)/\bbq$. This corresponds to a deformation $u(\theta)$ sharply peaked at $\theta = \pm\,\theta_0$. These states are the analogues of the particle-hole excitations of a Fermi liquid \cite{ips-kazi}. They are localised at the points of the Fermi surface whose velocity component along $\hat\bq$ matches $\Omega/|\bq|$, after the shift of $\Omega$ by $F_0$. Fig.~\ref{figph} shows such eigenstates in the collisionless limit, $F^I \rightarrow 0$, for $\bbq = 0.01$, obtained from the truncated chain with $N = 400$, for the Ising-nematic, single-$U(1)$, and $U(1)\times U(1)$ models. In all three cases, the peaks lie at the predicted angles $\pm\,\theta_0$. Since $F_0$ is nearly the same for the three kernels, the angles $\theta_0$ and the edges of the continuum almost coincide. Both parity sectors host such states. Their band is set by the rough channels, where the two sectors obey the same chain, and the edge is therefore identical in both sectors. The sectors differ in the relative sign of the peaks. In the even sector, the particle-hole pairs at $\pm\,\theta_0$ oscillate in phase and carry a density fluctuation and a longitudinal current. In the odd sector, $u(-\theta) = -\,u(\theta)$, and the pairs oscillate out of phase, which yields a transverse current without any density fluctuation. This distinction becomes important for the self-consistent fields of Secs.~\ref{sechartree} and \ref{secplasmon}, which act on the odd and even continuum states, respectively. The width of the peaks scales as $1/N$, and they turn into $\delta$-functions for $N \rightarrow \infty$. This is why the roots of $\det M$ inside the continuum depend on the truncation, in contrast to the discrete modes.

The edge of the continuum is given by $\bOmega_r + \text{Re}\, F_0(\alpha\,\bOmega_r) = \bbq$ \cite{ips-kazi}. Using Eq.~\eqref{eqF0asym}, it behaves as $\bOmega_r \simeq [\bbq/(c_R\, \alpha^{2/3})]^{3/2}$ for $\bbq \ll \bbq_*$ and approaches $\bOmega_r \simeq \bbq$ for $\bbq \gg \bbq_*$. Since the edge velocity vanishes as $\bbq^{1/2}$, the discrete modes, which disperse linearly, are separated from the continuum by a gap that grows relative to $\bbq$ for $\bbq \rightarrow 0$. For $\bbq \gtrsim 0.3$, the shear mode falls below the edge of the collisionless continuum, where it is no longer separated from the continuum by a gap and is identified only through Eq.~\eqref{eqselfcon}.

\subsubsection{Discrete modes in both parity sectors}

Fig.~\ref{figland} shows the landscape of the smallest eigenvalue of $M$ for the three models at $\bbq = 0.01$. In the even sector of the Ising-nematic problem, it reproduces qualitatively the landscape of Ref.~\cite{ips-qbe-coll}, and the three models lead to the same structures. The discrete modes, obtained from Eq.~\eqref{eqselfcon}, coincide with the isolated minima. The ridge of small eigenvalues that starts at the origin is formed by the roots of the truncated chain inside the continuum, i.e., by the particle-hole-like states discussed above. For these states, Eq.~\eqref{eqchain} gives $\bOmega = \bbq\cos\theta_0 - F_0(\alpha\,\bOmega_r)$. Their damping, $-\bOmega_i = \text{Im}\,F_0$, is the full out-scattering rate, because a deformation localised at $\pm\,\theta_0$ is rough and does not benefit from the forward-scattering cancellation. For a finite $N$, the standing waves of the chain also occupy the smooth channels, where $\text{Im}\,\Delta_\ell$ is smaller. The ridge therefore lies below the curve $-\bOmega_i = \text{Im}\,F_0$, which it approaches with increasing $N$, and it ends at the edge of the continuum, $\bOmega_r + \text{Re}\,F_0 = \bbq$ (see Appendix~\ref{appland}). The mode with the largest $\bOmega_r$ is the zero sound. The odd sector also hosts discrete modes, which have not been considered in Refs.~\cite{ips-kazi, ips-qbe-coll}.

\begin{figure}[t]
\centering
\includegraphics[width=0.98\textwidth]{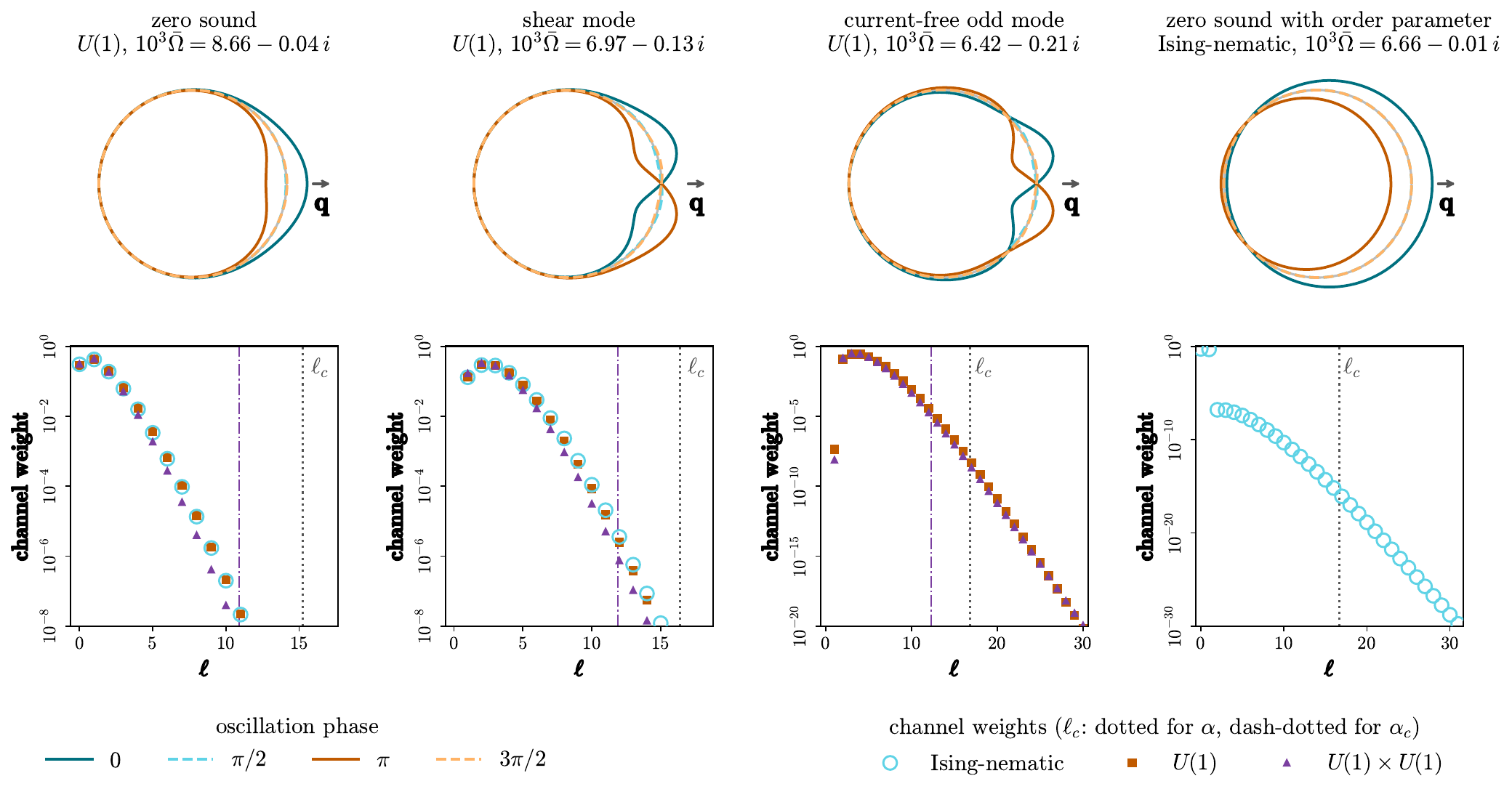}
\caption{Ising-nematic, single-$U(1)$, and $U(1)\times U(1)$ ($\varphi = 0$) models, $\bbq = 0.01$: zero sound, shear mode, current-free odd mode in the presence of the self-consistent gauge field, and Ising-nematic zero sound in the presence of the self-consistent order parameter for $\bq$ along a nematic axis (from left to right, cf. Sec.~\ref{sechartree}). Top: Fermi-surface snapshots, $1 + \text{Re}[e^{-i \gamma} u(\theta)]$, at the oscillation phases $\gamma$, with $u(\theta)$ normalised to a maximal deformation of $0.22$, for the model named in each panel. Bottom: weights of the angular-momentum channels, $w_0 \propto |u_0|^2$ and $w_\ell \propto 2\,|u_\ell|^2$ for $\ell \geq 1$, with $\sum_\ell w_\ell = 1$, for all models in which the mode exists.\label{figfs}}
\end{figure}

The physical content of the leading modes follows from the low harmonics of $u(\theta)$, with $\theta$ measured from $\bq$. The harmonic $u_0$ determines the density fluctuation, $\cos\theta$ and $\sin \theta$ the longitudinal and transverse current densities, and $\cos 2\theta$ and $\sin 2\theta$ the normal and shear components of the momentum-flux tensor, respectively \cite{Khoo_2019}. Fig.~\ref{figfs} shows the Fermi-surface deformations over one period, together with the weights of the channels. In both sectors, the deformation is confined to an angular window around $\hat\bq$, because the eigenvectors are localised at $\ell \lesssim \ell_c$. The zero sound distributes $29\%$ of its weight in the density, $43\%$ in the longitudinal current, and $20\%$ in the normal stress, and it represents a longitudinal compression wave of the Fermi surface. The leading odd-parity mode has no density fluctuation. Its weights of $14\%$ in the transverse current and $30\%$ in the shear stress show that it represents a transverse oscillation of the forward part of the Fermi surface, i.e., a shear wave. We therefore refer to it as the shear mode. It is the analogue of the shear sound of two-dimensional Fermi liquids, which requires a Landau parameter $F_1 > 1$ \cite{Khoo_2019}. Here, the binding arises instead from the potential well formed by the smooth channels, without any threshold. The deformations of the zero sound and of the shear mode turn out to be similar in the Ising-nematic and $U(1)\times U(1)$ models, whose channel weights differ from those of the single-$U(1)$ model by less than $0.04$ (Fig.~\ref{figfs}).

The lower islands of Fig.~\ref{figland} are the overtones of the zero sound and of the shear mode, i.e., the higher bound states of the well. In the limit $\bbq \rightarrow 0$, the chain reduces to the eigenvalue problem of a Jacobi matrix, i.e., a real symmetric tridiagonal matrix with positive off-diagonal elements [cf. Eq.~\eqref{eqstarkchain} below and Appendix~\ref{appland}]. For such matrices, the oscillation theorem of Gantmacher and Krein states that the eigenvector belonging to the $n^{\rm th}$ largest eigenvalue changes sign exactly $n - 1$ times \cite{gantmacher-krein}. Applied to the chain, the eigenvector of the $n^{\rm th}$ discrete mode in this limit changes sign $n - 1$ times as a function of $\ell$. Hence, the overtones describe oscillations of the Fermi surface with an increasingly fine angular structure. With increasing $n$, their eigenvectors extend to larger $\ell$, while the weights of the density and current channels decrease (Table~\ref{tabisl}). Accordingly, their velocities decrease, and their damping, which is controlled by $\text{Im}\,\Delta_\ell \propto \ell^2$, increases. The islands thereby approach the ridge of the continuum, and their sequence terminates where the well can no longer bind further states. As shown in Fig.~\ref{figland} and Appendix~\ref{appland}, the same continuum ridge and the same tower of overtones, with identical numbers of sign changes, appear in all three models.

The shear mode persists in the collisionless limit, $F^I \rightarrow 0$, where we find the undamped solutions $\bOmega = 8.658 \times 10^{-3}$ (zero sound) and $\bOmega = 6.974 \times 10^{-3}$ (shear mode) for $\bbq = 0.01$. This contradicts the conclusion of Ref.~\cite{ips-kazi}, adopted in Ref.~\cite{ips-qbe-coll}, that the odd sector of the Ising-nematic problem has no collective modes. We resolve this discrepancy in the following, first analytically and then by a controlled numerical test.

\subsubsection{Odd-parity sector and the role of the higher harmonics}

\begin{figure}[t]
\centering
\includegraphics[width=0.78\textwidth]{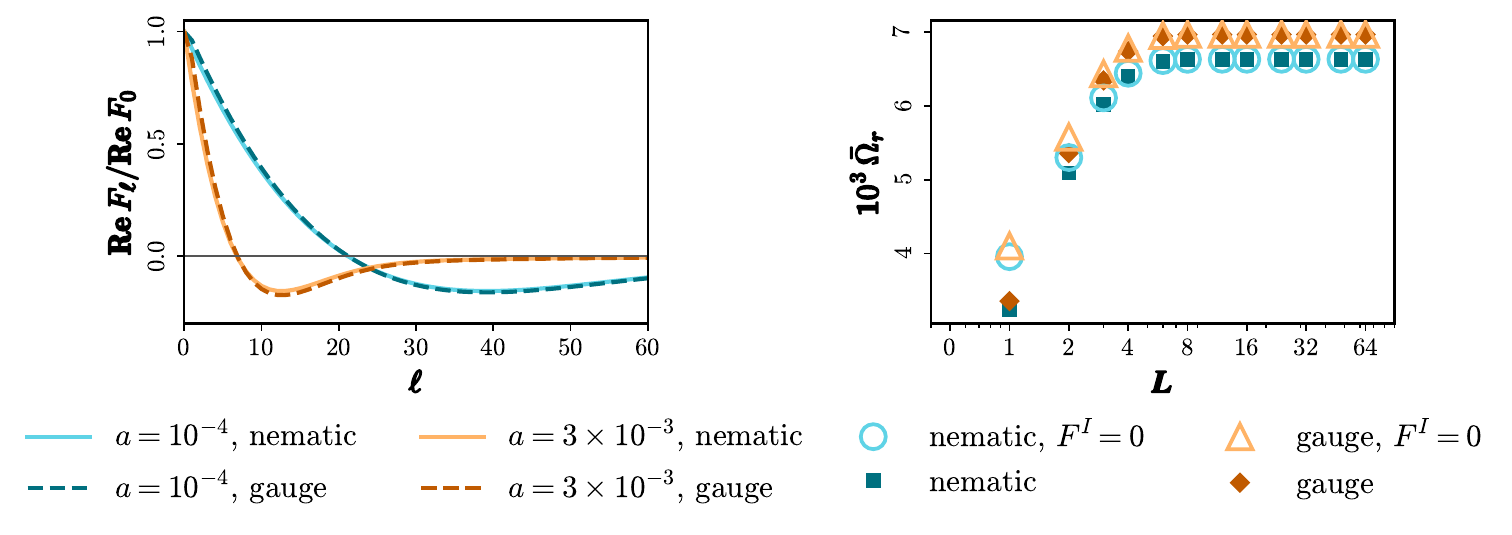}
\caption{Single-$U(1)$ model compared with the Ising-nematic case. Left: $\text{Re}\,F_\ell/F_0$ versus $\ell$. Right: real part of the leading odd-parity mode at $\bbq = 0.01$ versus the number $L$ of harmonics retained in the GLF ($F_\ell \equiv 0$ for $\ell > L$), with (filled symbols) and without (open symbols) the collision part, $F^I$. Missing symbols indicate the absence of an odd-parity mode.\label{figtrunc}}
\end{figure}

In Ref.~\cite{ips-kazi}, the odd sector of the Ising-nematic problem has been analysed in the collisionless limit by retaining $F_1$ and $F_2$ successively, with $F_\ell \equiv 0$ for all higher $\ell$. We first revisit the analytic argument of Ref.~\cite{ips-kazi}. If only the harmonics up to $\ell = L$ are kept, the sites $\ell > L$ of Eq.~\eqref{eqchain} have the uniform on-site energy $\bOmega + F_0$. Outside the continuum, the normalisable solution there is $u_\ell \propto \rho^\ell$, with
\begin{align}
\rho + \rho^{-1} = \frac{2\left( \bOmega + F_0 \right)}{\bbq}\,, \quad 0 < \rho < 1 \,,
\end{align}
which is $\rho_-$ of Ref.~\cite{ips-kazi}. Matching this solution to the sites $\ell \leq L$, with $u_0 = 0$, gives the mode conditions
\begin{align}
\label{eqoddL}
2\,\rho\, F_1 = \bbq \quad (L = 1) \,, \quad
\bbq^2 - 2\,\rho\, \bbq \, F_1 - 4 \,\rho^2 F_2 \left( \bOmega + F_0 - F_1 \right) = 0 \quad (L = 2) \,,
\end{align}
which coincide with those of Ref.~\cite{ips-kazi}. There, it has been argued that these conditions cannot be satisfied, because $\rho/\bbq = \mathcal O(1)$ while $F_{\ell > 0} \ll 1$. The estimate $\rho \propto \bbq$ holds only deep outside the continuum, $\bOmega + F_0 \gg \bbq$, where $\rho \simeq \bbq/[2(\bOmega + F_0)]$ and the condition for $L = 1$ reduces to $\bOmega = - \,\Delta_1 < 0$. A mode, however, lies close to the continuum, where $\rho = \mathcal O(1)$. The condition for $L=1$ then requires $F_1$ to exceed $\bbq/2$, rather than to be of order unity. Eliminating $\rho = \bbq/(2\,F_1)$, we obtain the explicit solution
\begin{align}
\label{eqoddL1}
\bOmega = \frac{\bbq^2}{4\, F_1} - \Delta_1 \,, \quad F_1 > \frac{\bbq}{2} \,.
\end{align}
Since $F_1 = F_0 - \Delta_1$, with $F_0 \simeq c_R\, a^{2/3}$ and $\Delta_1 \simeq 4\,a$ for the Ising-nematic problem, $F_1/\bbq$ grows for $\bbq \rightarrow 0$. To leading order, Eq.~\eqref{eqoddL1} yields $\bOmega \simeq \left[ \bbq^2 / \{ 4\, c_R\, \alpha^{2/3} (1 + 4\,\alpha) \} \right]^{3/5}$ and $F_1 \propto \bbq^{4/5}$, and the inequality is satisfied for $\bbq < \bbq_1 = 2\, c_R^3\, \alpha^2/(1 + 4\,\alpha)^2$. Hence, even the most severe truncation supports an odd-parity mode at small momenta, which disperses as $\bbq^{6/5}$, in analogy with the zero sound of the $F_0$ model. In the normalisation of Ref.~\cite{ips-kazi}, which also employs the frequency prescription with $c_R = 2^{4/3}$, $c_R$ and $\Delta_1$ are smaller by a factor of $2\,\pi$, which gives $\bbq_1 \simeq 1.1\times 10^{-3}$ for $\alpha = 0.1$ and $\bbq_1 \simeq 0.036$ for $\alpha = 0.8$, the limits of the range considered there. Since the true $F_1$ is smaller than $c_R\, a^{2/3}$, the actual window is narrower still, and the solutions are confined to momenta that a search over generic values of $\bbq$ easily misses. The condition for $L = 2$ is satisfied in a wider range of $\bbq$, since $F_2 > 0$ adds to the binding. Thus, the conclusion of Ref.~\cite{ips-kazi} rests on comparing $F_{\ell}$ with unity instead of $\bbq$.

The truncation itself is a second, independent issue. The chain of Eq.~\eqref{eqchain} contains the differences $\Delta_\ell = F_0 - F_\ell$ rather than the harmonics themselves. As shown in Fig.~\ref{figtrunc}, $F_\ell \simeq F_0$ for $\ell \ll \ell_c$. For example, $\text{Re}\,F_1/\text{Re}\,F_0 \simeq 0.90$ and $\text{Re}\,F_2/\text{Re}\,F_0 \simeq 0.81$ for $a = 2 \times 10^{-4}$, which is the relevant value at $\bbq = 0.01$, where $\ell_c \simeq 17$. Setting $F_\ell \equiv 0$ for $\ell > L$ replaces the small on-site energies $\Delta_\ell$ of these channels by $F_0$. This reduces the width of the potential well from $\ell_c$ to $L$, and it is therefore not a controlled approximation. The two parity sectors respond differently to this reduction. In the even sector, the boundary hopping $-\bbq$ acting on $u_0$ binds the zero sound even for $L = 0$, which is the $F_0$ model, and the higher harmonics change its dispersion from $\bbq^{6/5}$ to a linear one. In the odd sector, the condition $u_0 = 0$ acts as a hard wall, and no bound state exists for $L = 0$. Fig.~\ref{figtrunc} shows that, for $\bbq = 0.01$, the odd-parity mode appears for $L = 1$, in accordance with Eq.~\eqref{eqoddL1}, and its frequency converges for $L \gtrsim 12$, i.e., once the well extends to $\ell_c$. For $L = 1$, the collisionless mode of the Ising-nematic problem exists only for $\bbq \lesssim 0.013$, which is consistent with the leading-order estimate $\bbq_1 = 0.023$. When all harmonics are retained, the odd-parity mode exists for all $\bbq$ considered, up to $\bbq = 0.9$. The truncation analysis of the $U(1)\times U(1)$ model at $\varphi = 0$ turns out to be similar: the odd-parity mode appears for $L = 1$, and its frequency converges once the well is fully built up. The Ising-nematic critical Fermi surface therefore hosts discrete odd-parity modes, with the parameters listed in Table~\ref{tabmodes}, and the same holds for the gauge field.

\subsubsection{Dispersions and the limit $\bbq \rightarrow 0$}

\begin{figure}[t]
\centering
\includegraphics[width=0.98\textwidth]{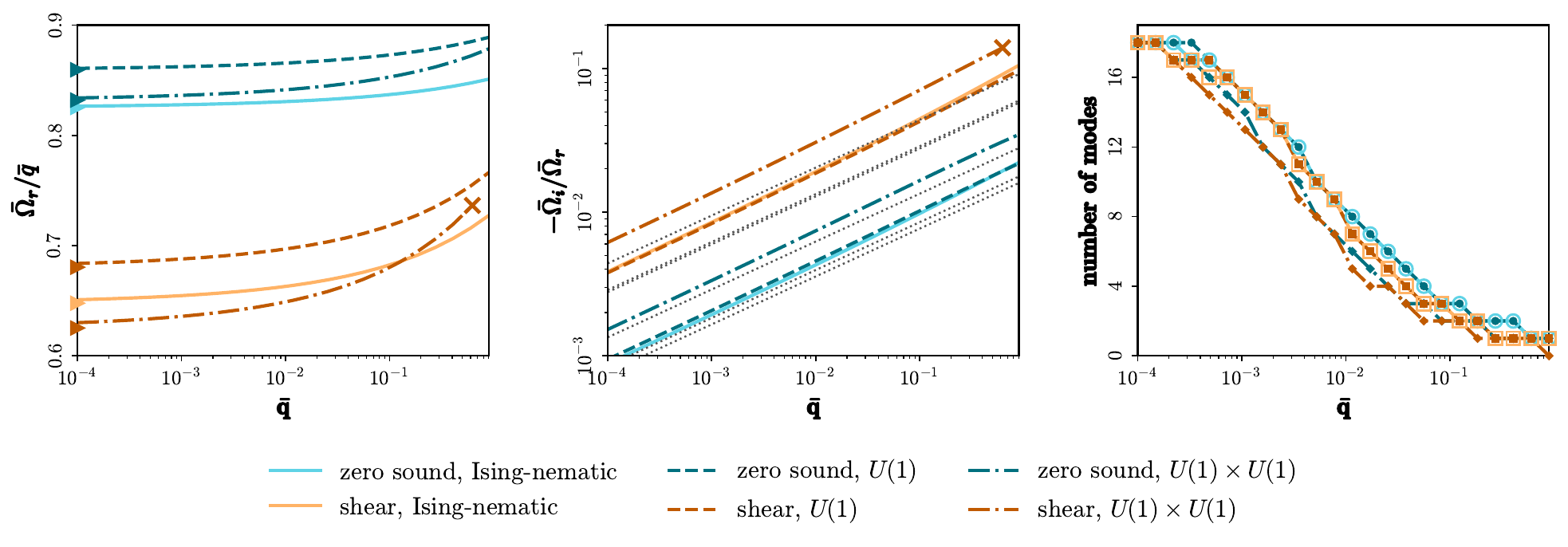}
\caption{Ising-nematic (solid), single-$U(1)$ (dashed), and $U(1)\times U(1)$ models at $\varphi = 0$ (dash-dotted): discrete modes of the $F_\ell$ model. Left: velocities of the zero sound and of the shear mode, with the $\bbq \rightarrow 0$ values obtained from Eq.~\eqref{eqstarkchain} marked by triangles. Middle: damping ratios, together with the first-order estimate of Eq.~\eqref{eqdamp} (dotted). Right: number of discrete modes in the even (circles) and odd (squares) sectors, with open symbols for the Ising-nematic case and diamonds for the $U(1)\times U(1)$ model. Crosses mark where the shear mode of the $U(1)\times U(1)$ model ceases to exist.\label{figdisp}}
\end{figure}

Fig.~\ref{figdisp} summarises the discrete modes for $10^{-4} \leq \bbq \leq 0.9$. The zero sound disperses linearly for $\bbq \rightarrow 0$, and its damping ratio vanishes as $\bbq^{1/3}$, which confirms the long-lived zero sound found for the Ising-nematic problem \cite{ips-qbe-coll}. The shear mode also disperses linearly, with a smaller velocity and a larger damping ratio, and both modes persist up to the largest momentum considered, $\bbq = 0.9$. The $U(1)\times U(1)$ model at $\varphi = 0$ shows the same dispersions and scaling, with smaller velocities and larger damping ratios (Table~\ref{tabmodes}). Its well is narrower, since $\ell_c \propto \alpha_c^{-1/3}$, and it therefore binds fewer discrete modes at a given $\bbq \lesssim 0.3$. Moreover, its shear mode ceases to exist above $\bbq \simeq 0.63$, where Eq.~\eqref{eqselfcon} no longer has a solution in the odd sector. The number of discrete modes grows as $\bbq \rightarrow 0$ in both sectors, roughly as $\bbq^{-1/3}$. This is the proliferation of discrete modes reported in Ref.~\cite{ips-qbe-coll}, and it is consistent with the pseudocontinuum anticipated in Ref.~\cite{else}.

All these features follow from the structure of the chain. For $\bbq \rightarrow 0$ at a fixed ratio $\bar v = \bOmega/\bbq$, the argument $a = \alpha\, \bar v\, \bbq$ of the GLF vanishes, and Eq.~\eqref{eqDelta} gives $\text{Re}\,\Delta_\ell = \alpha\, \bar v \,\bbq\, d_\ell$, with $d_\ell = 4\,\ell$ for the Ising-nematic problem and $d_\ell = 4\,\ell - 2$ for the gauge field. The chain thus becomes independent of $\bbq$:
\begin{align}
\label{eqstarkchain}
\bar v \, u_0 = u_1 \,, \quad
\bar v \left( 1 + \alpha \, d_\ell \right) u_\ell = \frac{u_{\ell - 1} + u_{\ell + 1}}{2}
\quad \text{for } \ell \geq 1 \,,
\end{align}
with $u_0 \equiv 0$ in the odd sector. The on-site term grows linearly with $\ell$, which confines every eigenstate, in analogy with the Wannier--Stark localisation in a uniform field. Each eigenvalue $\bar v_n$ therefore defines a linearly dispersing discrete mode, $\bOmega_n = \bar v_n \,\bbq$, and the number of such modes is unbounded for $\bbq \rightarrow 0$. At a finite $\bbq$, the linear growth of $\Delta_\ell$ saturates at $\ell \sim \ell_c$, and only the modes that are localised within $\ell \lesssim \ell_c \sim (\alpha \,\bbq)^{-1/3}$ survive, which explains the observed growth of their number. For $\alpha \ll 1$, the low-lying eigenstates extend over many sites, and Eq.~\eqref{eqstarkchain} reduces to the Airy equation, which yields
\begin{align}
\label{eqstark}
\bar v_n \simeq 1 - 2\, \kappa_n \, \alpha^{2/3} ,
\end{align}
where $\kappa_n$ denotes the $n^{\rm th}$ zero of $\text{Ai}'(-x)$ ($\kappa_1 \simeq 1.019$) in the even sector and of $\text{Ai}(-x)$ ($\kappa_1 \simeq 2.338$) in the odd sector. For the leading even-parity (odd-parity) mode, the relative deviation of Eq.~\eqref{eqstark} from the eigenvalues of Eq.~\eqref{eqstarkchain} decreases from $4 \times 10^{-4}$ ($2 \times 10^{-3}$) at $\alpha = 10^{-3}$ to $8 \times 10^{-7}$ ($3 \times 10^{-6}$) at $\alpha = 10^{-5}$. The velocities are smaller than $v_F$, while the modes remain well separated from the continuum, whose edge scales as $\bOmega \sim \bbq^{3/2}$ (cf. Fig.~\ref{figph}). The gauge field and the Ising-nematic order parameter lead to identical velocities at leading order in $\alpha$, because $d_\ell$ has the same slope in both cases. They differ at order $\alpha$ through the offset $-2$ in $d_\ell$, which reflects the suppression of backscattering by the transverse vertex. For $\alpha = 0.0325$, the solution of Eq.~\eqref{eqstarkchain} gives the values listed in Table~\ref{tabmodes}, which agree with the limits of the curves in Fig.~\ref{figdisp}.

The damping follows from the imaginary parts of $\Delta_\ell$ in Eq.~\eqref{eqDelta}. Treating them to first order gives
\begin{align}
\label{eqdamp}
\frac{\bOmega_i}{\bOmega_r} \simeq - \, C_n \, \bbq^{1/3} \,, \quad
C_n = c_\Delta\, \alpha^{4/3} \, \bar v_n^{1/3} \,
\frac{\sum_\ell \ell^2 \,|u_\ell|^2}{\sum_\ell \left( 1 + \alpha \, d_\ell \right) |u_\ell|^2} \,,
\end{align}
where $u_\ell$ is the eigenvector of Eq.~\eqref{eqstarkchain} (with $u_0 \rightarrow u_0/\sqrt 2$ in the even sector). Eq.~\eqref{eqdamp} reproduces the $\bbq^{1/3}$ scaling and underestimates the numerical damping ratios by $11$ to $19 \%$ for the zero sound and by $32$ to $45\%$ for the shear mode, as shown in Fig.~\ref{figdisp}. The shear mode is more strongly damped than the zero sound because its eigenvector extends over larger $\ell$.

\begin{table}[t]
\centering
\caption{Ising-nematic, single-$U(1)$, and $U(1)\times U(1)$ ($\varphi = 0$) models, $\alpha = \alpha_0 = 0.0325$: velocities $\bar v_n = \lim_{\bbq \rightarrow 0} \bOmega_r/\bbq$ of the two leading discrete modes in each sector, damping coefficients $C_1$ of Eq.~\eqref{eqdamp}, and the discrete modes at $\bbq = 0.01$ (in units of $10^{-3}$).\label{tabmodes}}
\setlength{\tabcolsep}{4pt}
\begin{tabular}{|l|c|c|c|c|c|c|}
\hline
 & \multicolumn{3}{c|}{even sector} & \multicolumn{3}{c|}{odd sector} \\
\cline{2-7}
 & nematic & $U(1)$ & $U(1)\times U(1)$ & nematic & $U(1)$ & $U(1)\times U(1)$ \\
\hline
$\bar v_1$, $\bar v_2$ & $0.826$, $0.559$ & $0.860$, $0.582$ & $0.832$, $0.518$ & $0.648$, $0.491$ & $0.680$, $0.511$ & $0.625$, $0.444$ \\
\hline
$C_1$ & $0.017$ & $0.018$ & $0.029$ & $0.060$ & $0.062$ & $0.095$ \\
\hline
 & $8.307 - 0.036\,i$ & $8.657 - 0.040\,i$ & $8.414 - 0.062\,i$ & $6.630 - 0.127\,i$ & $6.969 - 0.130\,i$ & $6.489 - 0.199\,i$ \\
$10^3\, \bOmega$ at $\bbq = 0.01$ & $5.837 - 0.228\,i$ & $6.085 - 0.236\,i$ & $5.539 - 0.358\,i$ & $5.233 - 0.340\,i$ & $5.456 - 0.348\,i$ & $4.898 - 0.523\,i$ \\
 & $4.815 - 0.453\,i$ & $4.997 - 0.465\,i$ & $4.446 - 0.698\,i$ & $4.467 - 0.573\,i$ & $4.634 - 0.584\,i$ & $4.101 - 0.877\,i$ \\
\hline
\end{tabular}
\end{table}

Overall, the transverse gauge field raises the velocities of all discrete modes by about $4$ to $5\%$ relative to the Ising-nematic order parameter. This originates from the reduced on-site terms, $\text{Re}\,\Delta_\ell$, which reflect the suppression of large-angle scattering by the factor of $\cos^2(\theta/2)$. The damping ratios of the two problems differ by less than $10\%$ for all $\bbq$. For $\bbq \lesssim 10^{-2}$, the zero sound of the gauge problem is $7\%$ more damped, and its shear mode is $2\%$ less damped.

\subsection{Self-consistent gauge field and order parameter}
\label{sechartree}

\begin{figure}[t]
\centering
\includegraphics[width=0.98\textwidth]{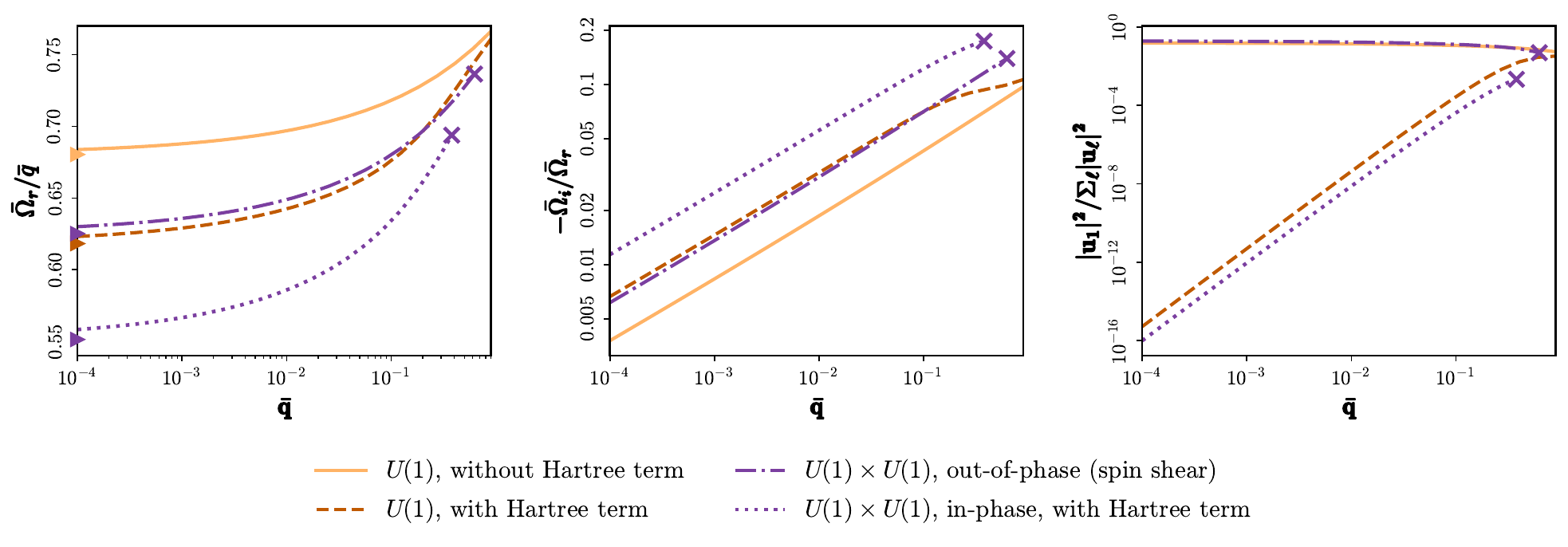}
\caption{Single-$U(1)$ and $U(1)\times U(1)$ ($\varphi = 0$) models: leading odd-parity mode without and with the self-consistent transverse gauge field. For the $U(1)\times U(1)$ model, the in-phase channel couples to $a_c$, while the out-of-phase (spin-shear) channel is unaffected. Left: velocities, with the $\bbq \rightarrow 0$ limits marked by triangles. Middle: damping ratios. Right: weight of the transverse-current channel, $\ell = 1$. Crosses mark where the $U(1)\times U(1)$ modes cease to exist.\label{fighartree}}
\end{figure}

The exchange processes in Eq.~\eqref{eqqbe} involve gauge bosons with momenta $\bp - \bp'$. In addition, a collective mode with momentum $\bq$ generates a coherent gauge field at $\bq$, which acts back on all fermions. This direct (Hartree) process corresponds to the bubble chain of the random-phase approximation (RPA). In the field-theoretic analyses of the critical Fermi surface, it is resummed into the Landau-damped propagator \cite{metlsach1, zou-chowdhury1}, while the QBE analyses of Refs.~\cite{kim_qbe, nave2007transport} neglect the dependence of the gauge propagator on the fermion distribution. For the density response of solvable models, the analogous step is the RPA treatment of the Coulomb interaction, which converts the zero sound into a plasmon \cite{debanjan}. The temporal and longitudinal components of the gauge field are screened \cite{zou-chowdhury1}, and they produce at most a short-range interaction in the $\ell = 0$ channel, which we do not consider. The transverse component couples to the current through $\hat\bk \cdot \hat{\mathbf e}_T(\bq) = \sin\theta$, and it therefore affects only the transverse current, i.e., the $\ell = 1$ channel of the odd sector.

The coherent field obeys Amp\`ere's law, and it drives the GDF through the work done by the transverse electric field, while the current is carried by the GDF alone (Appendix~\ref{apphartree}). As a result, Eq.~\eqref{eqqbe} acquires the term $(8\,\alpha/\bbq^2)\, \bOmega \sin \theta \; u_1$ [cf. Eq.~\eqref{eqqbeh}], and the odd-sector chain is modified only on the site $\ell = 1$:
\begin{align}
\label{eqhartree}
\left[ \bOmega \left( 1 + \frac{4\, \alpha}{\bbq^2} \right) + \Delta_1 \right] u_1 - \frac{\bbq}{2} \, u_2 = 0 \,.
\end{align}
The mode condition becomes $\bOmega = - \,\mu_j \big( D^{-1} B \big)$, where $D = \text{diag}(1 + 4\,\alpha/\bbq^2, 1, 1, \ldots)$.

For $\bbq \rightarrow 0$, the factor $4\,\alpha/\bbq^2$ diverges and forces $u_1 \rightarrow 0$, i.e., the gauge field suppresses the transverse current. The transverse current response is then dominated by the overdamped gauge mode, $\bOmega \simeq - \, i \, \bbq^3/(8\,\alpha)$, and the shear mode of Sec.~\ref{secfl} no longer carries a transverse current. Fig.~\ref{fighartree} shows that the odd sector nevertheless retains a discrete mode, whose $\ell = 1$ weight decreases as $\bbq^4$ and falls below $10^{-8}$ at $\bbq = 10^{-2}$. As shown in Fig.~\ref{figfs}, it is a current-free shear deformation, carried mainly by the channels $\ell = 2$ to $4$. Its velocity approaches $\bar v = 0.618$ for $\bbq \rightarrow 0$, which is the leading eigenvalue of Eq.~\eqref{eqstarkchain} for the odd sector with $u_1 \equiv 0$. At $\bbq = 0.01$, we find $\bOmega = (6.424 - 0.208\, i) \times 10^{-3}$. Its damping ratio also scales as $\bbq^{1/3}$, but it is larger than that of the shear mode by about $75\%$ for $\bbq \lesssim 10^{-2}$, because the eigenvector extends to larger $\ell$. For larger $\bbq$, the barrier $4\,\alpha/\bbq^2$ becomes of order unity, and the mode continuously recovers the transverse current and the properties of the shear mode. The barrier acts on every odd-parity state, including the particle-hole-like continuum of Sec.~\ref{secfl}. For $\bbq = 0.01$, the continuum states of Fig.~\ref{figph} retain their peaks at $\pm\,\theta_0$, while their $\ell = 1$ weight drops below $4 \times 10^{-7}$. The transverse current carried by the particle-hole pairs is thus also screened. The even sector, which contains the zero sound and its tower of discrete modes, is not affected by the transverse gauge field.

For the $U(1)\times U(1)$ model, the in-phase and out-of-phase odd deformations of the two species couple to $a_c$ and $a_s$, respectively, with $\alpha$ in Eq.~\eqref{eqhartree} replaced by $\alpha_c$ or $\alpha_s$. Both acquire diverging factors for $\bbq \rightarrow 0$ at all points of the fixed line except its end point, $\varphi = 0$, where the out-of-phase channel decouples from the gauge fields and retains a current-carrying counterflow shear mode. Fig.~\ref{fighartree} shows both channels at $\varphi = 0$. The in-phase channel couples to $a_c$ with the larger coupling $\alpha_c$. Its current-free mode has a deformation similar to that of the single-$U(1)$ model (Fig.~\ref{figfs}), but it is slower and more strongly damped, and it ceases to exist above $\bbq \simeq 0.38$. The out-of-phase mode keeps its transverse current throughout its range of existence, $\bbq \lesssim 0.63$. This end point describes a spinon Fermi surface with two spin species, which carry the same charge under a single gauge field [cf. Eq.~\eqref{eqactu1u1} with $e_s = 0$]. The out-of-phase deformations are then antisymmetric in spin, and the surviving mode is a spin-shear mode, which carries a transverse spin current without any charge current of the spinons. Since the Fock terms do not mix the two species, its dispersion and damping coincide with those of the shear mode at $\varphi = 0$ in Sec.~\ref{secu1u1}. For candidate spin liquids, such as $\kappa$-(BEDT-TTF)$_2$Cu$_2$(CN)$_3$ \cite{MOTRUNICH, LEE_U1}, this is the shear deformation that couples to spin-transport probes, such as the injection of spin currents \cite{chatterjee2015}.

\begin{figure}[t]
\centering
\includegraphics[width=0.75 \textwidth]{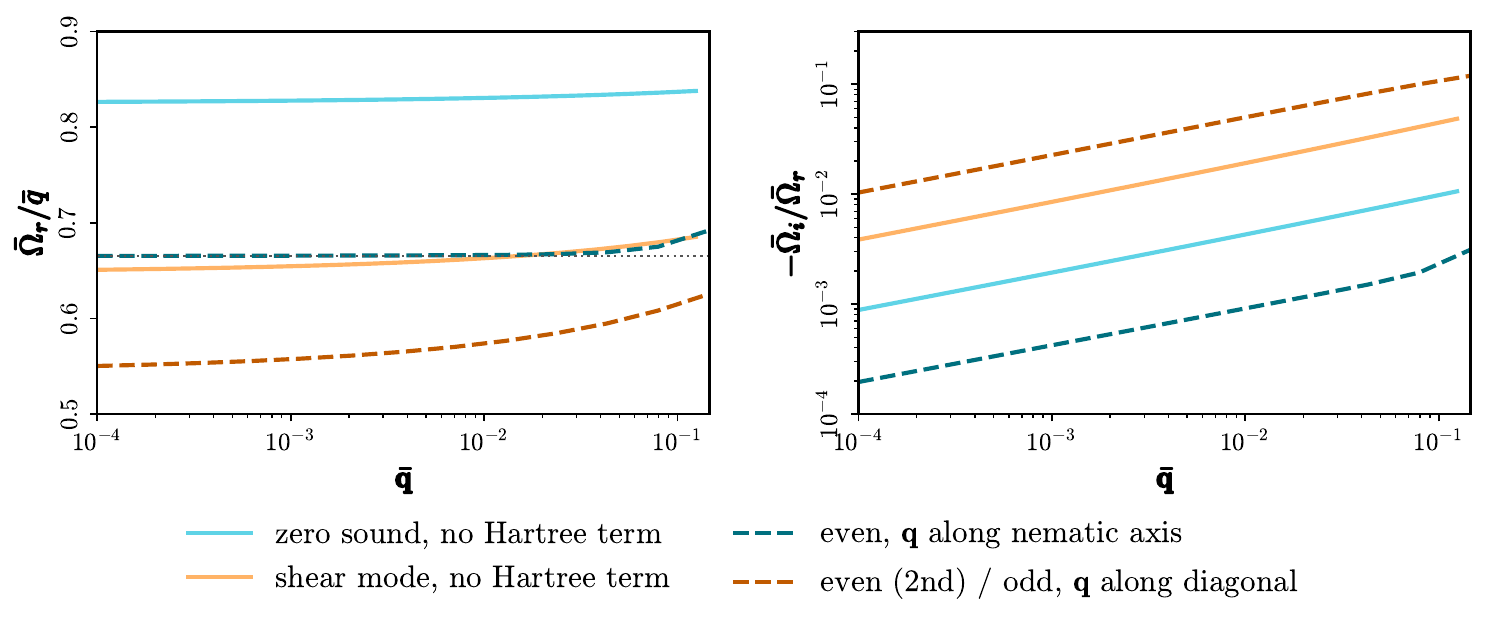}
\caption{Ising-nematic model with the self-consistent order parameter: velocity (left) and damping ratio (right) of the leading modes for $\bbq$ along a nematic axis (even sector) and along a diagonal (odd sector), compared with the zero sound and shear mode without the Hartree term. The dotted line marks $[2\,(1+4\,\alpha)]^{-1/2}$.\label{fignemh}}
\end{figure}

The Ising-nematic problem has an analogous Hartree term, which has also been omitted in Refs.~\cite{ips-zero-mode, ips-kazi, ips-qbe-coll}. The order parameter, $\phi$, couples to the $d$-wave density, $g \int \phi \cos(2\,\theta_\bk)\, \psi^\dagger_\bk \psi_\bk$, where $\theta_\bk$ is measured from a nematic axis \cite{metlsach1}. A collective mode with momentum $\bq$ generates the coherent field $\langle \phi \rangle$ and the Hartree self-energy $\delta \Sigma^R_{\rm H} = g \cos(2\,\theta_\bk)\, \langle \phi \rangle$. As for the transverse gauge field in Appendix~\ref{apphartree}, it adds $- \,\Omega\, \delta\Sigma^R_{\rm H}/(2\,\pi)$ to the kinetic equation, and the $d$-wave density is $\rho_d = 2\,\pi\, N_0 \langle \cos(2\,\theta_\bk)\, u \rangle - g\, N_0 \langle \phi \rangle/2$, where $\langle \ldots \rangle$ denotes the angular average. The static equation of motion of the order parameter is $(|\bq|^2 + r) \langle \phi \rangle = - \, g\, \rho_d$. At the QCP, the bare mass is tuned to $r = g^2 N_0/2$, where the static susceptibility diverges, and the Thomas--Fermi term of $\rho_d$ cancels $r$ exactly. Hence, $\langle \phi \rangle = - \, 2\,\pi\, g\, N_0 \langle \cos(2\,\theta_\bk)\, u \rangle/|\bq|^2$, and the kinetic equation acquires the term $(8\,\alpha/\bbq^2)\, \bOmega \cos(2\,\theta_\bk) \langle \cos(2\,\theta_\bk)\, u \rangle$, with $\alpha = g^2/(16\,\pi\, v_F\, k_F)$. This has the same sign and magnitude as the transverse term of Eq.~\eqref{eqqbeh}, as both interactions are attractive. Unlike the gauge field, the form factor $\cos(2\,\theta_\bk)$ refers to the lattice axes, whereas the angle $\theta$ of the chain is measured from $\bq$. Writing $\theta_\bk = \theta + \theta_\bq$, where $\theta_\bq$ is the angle of $\bq$ from the nematic axis, we obtain
\begin{align}
\label{eqformfactor}
\cos \!\left( 2\,\theta_\bk \right) = \cos \!\left( 2\,\theta_\bq \right) \cos \!\left( 2\,\theta \right) - \sin \!\left( 2\,\theta_\bq \right) \sin \!\left( 2\,\theta \right) .
\end{align}
The first term is even in $\theta$ and the second is odd. Hence, the barrier $1 + 4\,\alpha/\bbq^2$ of Eq.~\eqref{eqhartree} acts on the $\ell = 2$ channel of the even sector for $\bq$ along a nematic axis, $\theta_\bq = 0$, and of the odd sector for $\bq$ along a diagonal, $\theta_\bq = \pi/4$. The exchange terms are treated with the angle-independent vertex of Ref.~\cite{ips-qbe-coll}, while the form factor is retained in the Hartree term, where it determines the channel.

Fig.~\ref{fignemh} shows the consequences. For $\bq$ along a nematic axis, the barrier decouples the channels $\ell = 0, 1$ from $\ell \geq 3$. The zero sound is then confined to the density and the longitudinal current, i.e., to a dilation and a rigid shift of the Fermi surface (fourth column of Fig.~\ref{figfs}). Eliminating $u_1$ gives $\bOmega\, (\bOmega + \Delta_1) = \bbq^2/2$, i.e., $\bOmega_r \simeq \bbq/\sqrt{2\,(1 + 4\,\alpha)} = 0.665\, \bbq$, and a damping ratio $c_\Delta\, \alpha^{4/3} \bOmega_r^{1/3}/[2\,(1 + 4\,\alpha)]$, which agrees with the numerics to within $6\%$ at $\bbq = 10^{-4}$ and is smaller than that of the zero sound without the Hartree term by a factor of about $4.5$. At $\bbq = 0.01$, we find $\bOmega = (6.663 - 0.006\, i) \times 10^{-3}$, compared with $(8.307 - 0.036\, i) \times 10^{-3}$ without the Hartree term. The remaining modes live in the channels $\ell \geq 3$, and they have the frequencies $(5.737 - 0.286\,i)\times 10^{-3}$, $(4.704 - 0.538\,i)\times 10^{-3}$, and so on. For $\bq$ along a diagonal, the barrier separates the site $\ell = 1$ from $\ell \geq 3$ in the odd sector. The isolated site $\ell = 1$ supports no propagating mode, and the shear mode disappears. The remaining odd-parity modes are again those of the channels $\ell \geq 3$, and they are degenerate with the corresponding even-parity modes. The collective modes of the Ising-nematic critical Fermi surface are therefore anisotropic. The zero sound propagates with the velocity $0.665\, v_F$ along the nematic axes, and with $0.826\, v_F$ along the diagonals, where the even sector is unaffected. The shear mode exists only for $\bq$ along the nematic axes, where the odd sector is unaffected. For intermediate directions, the Hartree term couples the two sectors.

\section{Collective modes of the $U(1)\times U(1)$ model}
\label{secu1u1}

For the $U(1)\times U(1)$ model, the GLF of Eq.~\eqref{eqglfu1u1} contains the two couplings through $\alpha_c$ and $\alpha_s$. We parametrise the RG fixed line \cite{ips-nfl-u1, zou-chowdhury1} by an angle $\varphi \in [0, \pi/2]$ as
\begin{align}
\label{eqphi}
\alpha_c = \alpha_0 \left( 2\cos^2 \varphi \right)^{3/2} , \quad
\alpha_s = \alpha_0 \left( 2 \sin^2 \varphi \right)^{3/2} ,
\end{align}
which keeps $\alpha_c^{2/3} + \alpha_s^{2/3} \propto \tilde e_c + \tilde e_s$ fixed. The symmetric point, $\varphi = \pi/4$, corresponds to $e_c = e_s$ and reproduces the GLF of the single-$U(1)$ model with $\alpha = \alpha_0$. The end point $\varphi = 0$ corresponds to $e_s = 0$, where both species couple only to $a_c$. The exchange symmetry maps $\varphi$ to $\pi/2 - \varphi$, and we restrict ourselves to $\varphi \leq \pi/4$.

The asymptotic forms of Sec.~\ref{secharm} show that the collective modes involve three distinct combinations of the couplings. The $\ell = 0$ harmonic, $F_0 \simeq c \, \bOmega^{2/3} \, (\alpha_c^{2/3} + \alpha_s^{2/3})/2$, depends only on the combination that is fixed along the line. Consequently, the $F_0$ model of Sec.~\ref{secf0} and the edge of the particle-hole continuum are identical at every point of the fixed line. In contrast, the slope of $\text{Re}\,\Delta_\ell$ is controlled by $\alpha_{\rm eff} = (\alpha_c + \alpha_s)/2 \propto e_c^2 + e_s^2$, and $\text{Im}\,\Delta_\ell$ by $\alpha_I^{4/3} = (\alpha_c^{4/3} + \alpha_s^{4/3})/2$. Both vary along the line, with
\begin{align}
\frac{\alpha_{\rm eff}}{\alpha_0} = \sqrt 2 \left( \cos^3 \varphi + \sin^3 \varphi \right) , \quad
\left( \frac{\alpha_I}{\alpha_0} \right)^{4/3} = 2 \left( \cos^4 \varphi + \sin^4 \varphi \right) .
\end{align}
For $\bbq \rightarrow 0$, the velocities and damping coefficients of the discrete modes therefore follow from Eqs.~\eqref{eqstarkchain} and \eqref{eqdamp}, with $\alpha \rightarrow \alpha_{\rm eff}$ in the chain and $\alpha^{4/3} \rightarrow \alpha_I^{4/3}$ in $C_n$.

\begin{figure}[t]
\centering
\includegraphics[width=0.75 \textwidth]{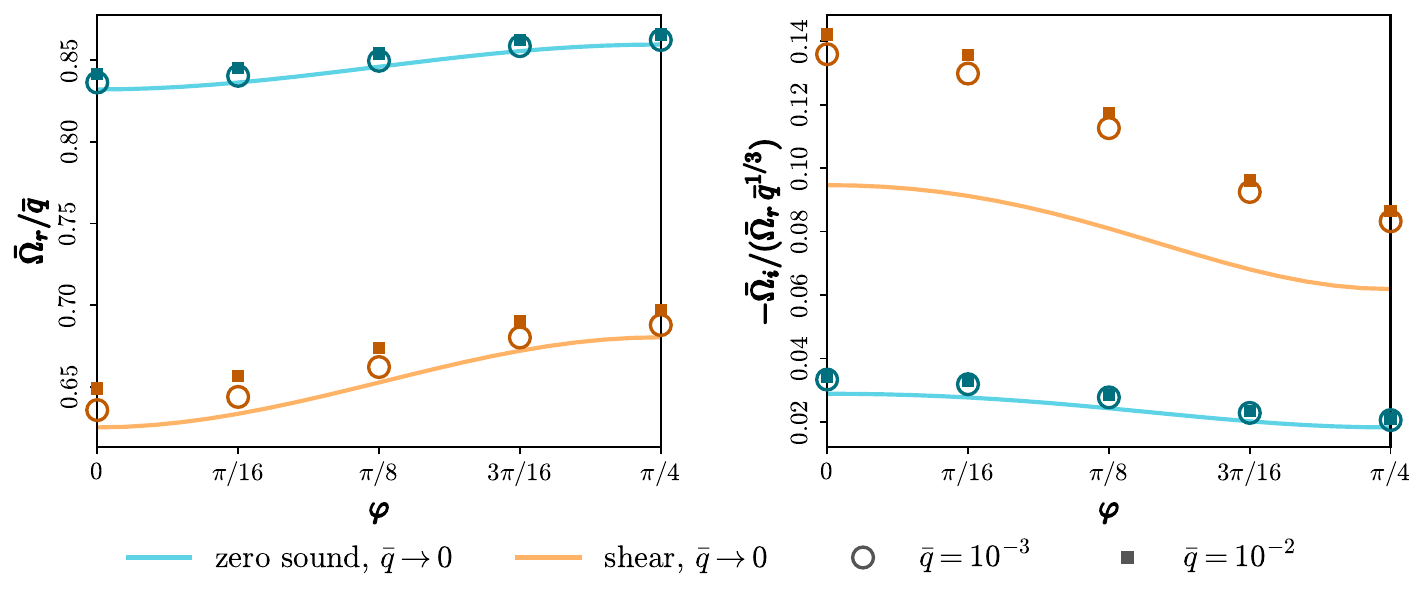}
\caption{$U(1)\times U(1)$ model: zero sound and shear mode along the RG fixed line, parametrised by $\varphi$ [cf. Eq.~\eqref{eqphi}], for $\alpha_0 = 0.0325$. Left: velocities. Right: damping ratios divided by $\bbq^{1/3}$. Curves show the $\bbq \rightarrow 0$ results obtained from Eqs.~\eqref{eqstarkchain} and \eqref{eqdamp}, and symbols show the numerical solutions of the $F_\ell$ model.\label{figu1u1}}
\end{figure}

Fig.~\ref{figu1u1} shows the zero sound and the shear mode along the fixed line. The symmetric point, $\varphi = \pi/4$, maximises the velocities and minimises the damping, since $\alpha_{\rm eff}$ and $\alpha_I$ are smallest there. Towards $\varphi = 0$, $\alpha_{\rm eff}$ grows by a factor of $\sqrt 2$, and the $\bbq \rightarrow 0$ velocities decrease from $0.860$ to $0.832$ (zero sound) and from $0.680$ to $0.625$ (shear mode). At the same time, the damping coefficients increase by about $55\%$. The numerical solutions for $\bbq = 10^{-3}$ and $10^{-2}$ follow the same trends, with the residual offsets from the $\bbq \rightarrow 0$ curves arising from the $\bbq^{1/3}$ corrections discussed in Sec.~\ref{secfl}. Hence, although all points of the fixed line share the same $F_0$ model and the same particle-hole continuum, their discrete collective modes are distinct. The collective modes thus resolve the degeneracy of the fixed line, which is expected to be lifted only at three-loop order in the RG analysis \cite{ips-nfl-u1}.

\section{Plasmons in the presence of Coulomb interactions}
\label{secplasmon}

\begin{figure}[t]
\centering
\includegraphics[width=0.75 \textwidth]{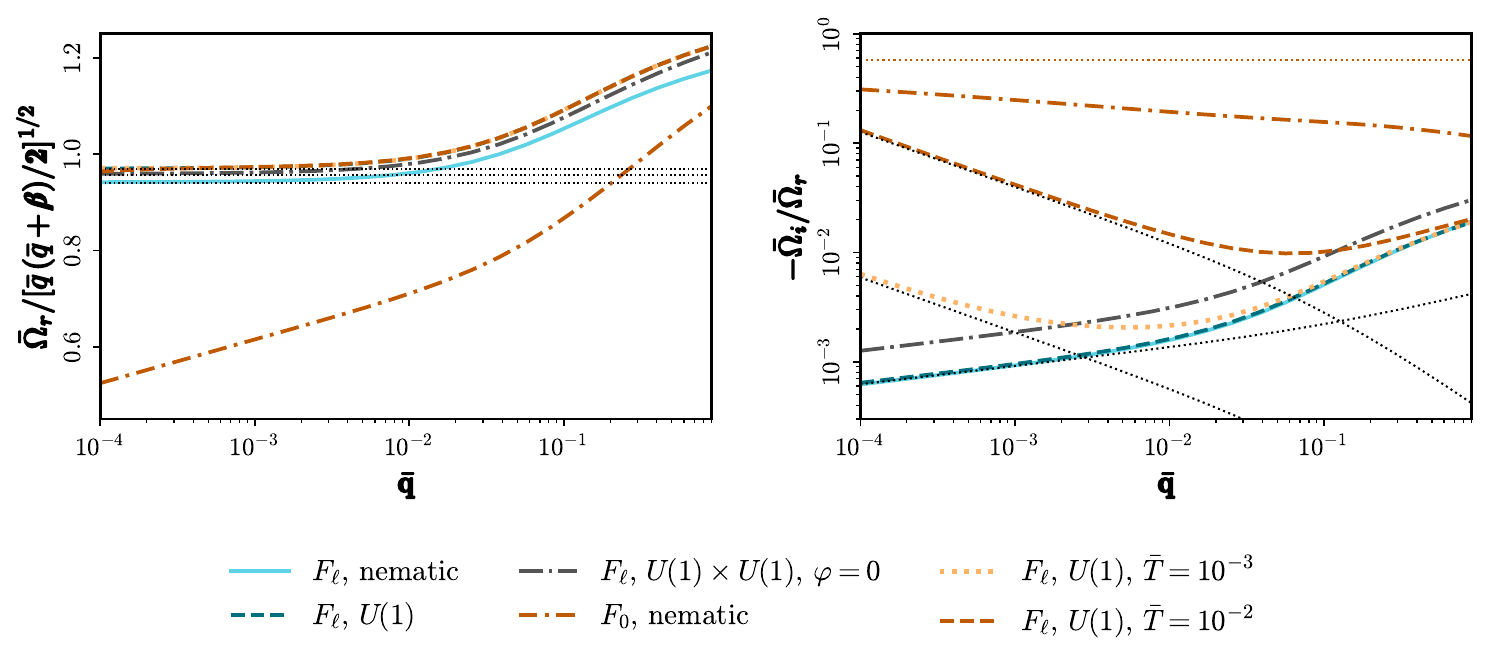}
\caption{Ising-nematic, single-$U(1)$, and $U(1)\times U(1)$ models with the long-range Coulomb interaction, $\beta = 0.1$: plasmon of the $F_\ell$ model, compared with the $F_0$ model, at $T = 0$ unless indicated. Left: real part, normalised to the free-fermion plasmon, with the limits $(1 + d_1\,\alpha)^{-1/2}$ of Eq.~\eqref{eqplasmon} (dotted). Right: damping ratio, with Eq.~\eqref{eqplasmon} for the single $U(1)$ at $T = 0$, $\Gamma_1/[2\,\bOmega_r (1 + 2\,\alpha)]$ at $T > 0$, and $1/\sqrt 3$ for the $F_0$ model (dotted).\label{figplasmon}}
\end{figure}

If the fermions carry the electric charge, $e_c$, the density fluctuation of a collective mode generates a coherent scalar potential through the long-range Coulomb interaction, and the zero sound is replaced by a plasmon. This applies to the Ising-nematic critical metal, and to the gauge-field models whenever the fermions that form the critical Fermi surface are charged. For a spinon Fermi surface, the fermions are neutral, and the temporal component of the emergent gauge field is screened. It then produces only a short-range interaction, which shifts the zero sound without changing its linear dispersion. Plasmons of three-dimensional semimetals, including Luttinger, multifold, and nodal-ring semimetals, have been studied in Refs.~\cite{ips-plasmon-luttinger-aop, ips-plasmon-luttinger-epjb, ips-nr-plasmon, ips-vnr-plasmon, ips-tsm-plasmon, ips-plasmon-rsw-kw}. In contrast, the plasmon of an NFL has been studied in Ref.~\cite{ips-zero-mode}, where the Coulomb interaction has been added to a kinetic equation with a phenomenological damping rate. Here, we derive the corresponding term within the Keldysh formalism, with the collision integral included through the GLF.

The Coulomb interaction is $V(\bq) = 2\,\pi\, e_c^2/(\varepsilon\, |\bq|)$, where $\varepsilon$ is the background dielectric constant. The coherent scalar potential, $U$, produces the Hartree self-energy $\delta\Sigma^R_{\rm H} = U$, independent of $\theta$, and, as for the transverse gauge field in Appendix~\ref{apphartree}, it adds $- \,\Omega\, U/(2\,\pi)$ to the left-hand side of the kinetic equation for $u(\theta)$. The density fluctuation contains, besides the contribution of the GDF, the static response of all the occupied states, which is not cancelled by a diamagnetic term in this case:
\begin{align}
\delta\rho = N_0 \int \frac{d\theta}{2\,\pi} \int d\xi_\bk \,\delta n_\bk = 2\,\pi\, N_0\, u_0 - N_0\, U \,.
\end{align}
The second term is the Thomas--Fermi screening of the potential \cite{kamenev}. Poisson's equation, $U = V(\bq)\, \delta\rho$, then gives $U = 2\,\pi\, N_0 V\, u_0/(1 + N_0 V)$, and the kinetic equation acquires the term $- \,\bOmega\, N_0 V\, u_0 /(1 + N_0 V)$ after division by $v_F\, k_F$. With $N_0 V = \beta/\bbq$ and the dimensionless Coulomb coupling $\beta = e_c^2/(\varepsilon\, v_F)$, the projection onto the $\ell = 0$ channel changes only the boundary site of the even sector in Eq.~\eqref{eqchain}, which becomes
\begin{align}
\label{eqcoulrow}
\frac{\bOmega\, u_0}{1 + \beta/\bbq} - \bbq\, u_1 = 0 \,.
\end{align}
For free fermions, the solution $u(\theta) = \bOmega\, u_0\, N_0 V/[(1 + N_0 V)(\bOmega - \bbq\cos\theta)]$ is consistent only if $\bar v/\sqrt{\bar v^2 - 1} = 1 + \bbq/\beta$, with $\bar v = \bOmega/\bbq$. For $\bbq \ll \beta$, this gives $\Omega^2 = 2\,\pi\, n\, e_c^2\, |\bq|/(\varepsilon\, m)$, which is the plasmon of a two-dimensional electron gas \cite{pines}, and it confirms Eq.~\eqref{eqcoulrow}. The odd sector is not affected. For $\bbq \ll \beta$, the boundary term is large, and the plasmon has $\bOmega \gg \bbq$. The hopping is then a small perturbation, and eliminating $u_1$ yields $\bOmega \left( \bOmega + \Delta_1 \right) \simeq \bbq \left( \bbq + \beta \right)/2$. Using Eq.~\eqref{eqDelta}, with $\text{Re}\,\Delta_1 = d_1\, a$, where $d_1 = 4$ for the Ising-nematic problem and $d_1 = 2$ for the gauge field (cf. Sec.~\ref{secfl}), we obtain
\begin{align}
\label{eqplasmon}
\bOmega_r \simeq \sqrt{ \frac{\beta\, \bbq}{2 \left( 1 + d_1\,\alpha \right)} } \,, \quad
\frac{\bOmega_i}{\bOmega_r} \simeq - \, \frac{c_\Delta\, \alpha^{4/3}\, \bOmega_r^{1/3}}{2 \left( 1 + d_1\,\alpha \right)} \propto - \,\bbq^{1/6} \,.
\end{align}
The plasmon thus retains the $\sqrt{\bbq}$ dispersion of a two-dimensional electron gas, with a prefactor reduced by the generalised Landau interaction in the $\ell = 1$ channel, while its damping ratio vanishes as $\bbq^{1/6}$. Since the transverse vertex halves $\text{Re}\,\Delta_1$, the plasmon of the gauge problem is faster than the Ising-nematic one. Fig.~\ref{figplasmon} shows the numerical solutions for $\beta = 0.1$, obtained with the exact mode condition of Eq.~\eqref{eqselfcon}. They agree with Eq.~\eqref{eqplasmon} to within $0.2\%$ (dispersion) and $3\%$ (damping ratio) at $\bbq = 10^{-4}$, and they cross over to the zero sound for $\bbq \gtrsim \beta$.

The $F_0$ model leads to a qualitatively different result, because it replaces $\Delta_1$ by $F_0$. Since $F_0 \propto \bOmega^{2/3}$ exceeds $\bOmega$ for $\bOmega \lesssim \bbq_*$, the condition $\bOmega\, F_0 \simeq \beta\, \bbq/2$ gives $\bOmega \propto \bbq^{3/5}$, and the damping ratio approaches $c_I/c_R = 1/\sqrt 3$ for $\bbq \rightarrow 0$, as for the zero sound in Eq.~\eqref{eqf0asym}. Since $\bOmega/F_0 \propto \bOmega^{1/3}$, this limit is approached very slowly, and it is not yet reached in the momentum range of Fig.~\ref{figplasmon}. As for the zero sound, the strong damping in the $F_0$ model is an artefact of neglecting the forward-scattering cancellation, which is encoded in the higher harmonics. The plasmon damping in Ref.~\cite{ips-zero-mode}, which has been introduced phenomenologically, is therefore replaced by $\text{Im}\,\Delta_1 \propto a^{4/3}$.

The remaining even-parity discrete modes survive in the presence of the Coulomb interaction. Eliminating $u_0$ from Eq.~\eqref{eqcoulrow} adds $- \,\bbq(\bbq + \beta)/(2\,\bOmega)$ to the on-site energy of the site $\ell = 1$, which acts as a barrier for the modes with $\bOmega \ll \sqrt{\beta\,\bbq}$. These modes are therefore carried by the channels $\ell \geq 2$, with a suppressed longitudinal current and a density fluctuation screened by the factor $(1 + \beta/\bbq)^{-1}$. For $\bbq = 0.01$, we find the plasmon at $\bOmega = (23.230 - 0.038\,i)\times 10^{-3}$ and the screened discrete modes at $\bOmega = (6.398 - 0.211\, i) \times 10^{-3}$, $(5.129 - 0.449\, i) \times 10^{-3}$, and $(4.419 - 0.698\,i)\times 10^{-3}$ for the gauge field. Since the channels $\ell \geq 2$ obey the same chain in both parity sectors, these frequencies nearly coincide with those of the current-free odd-parity modes of Sec.~\ref{sechartree}, $(6.424 - 0.208\,i)\times 10^{-3}$ and $(5.141 - 0.447\, i)\times 10^{-3}$. The Coulomb interaction in the even sector and the self-consistent transverse field in the odd sector thus play analogous roles, and they leave nearly degenerate pairs of neutral and current-free deformations of the critical Fermi surface.

For the $U(1)\times U(1)$ theory with charged fermions, the plasmon follows from the same chain with the GLF of Eq.~\eqref{eqglfu1u1}. Eq.~\eqref{eqplasmon} then holds with $d_1\,\alpha \rightarrow 2\,\alpha_{\rm eff}$ and $\alpha^{4/3} \rightarrow \alpha_I^{4/3}$ (cf. Sec.~\ref{secu1u1}). At the end point $\varphi = 0$ of the fixed line, the plasmon is slower by $1\%$ and twice as damped as at the symmetric point, as shown in Fig.~\ref{figplasmon}. At nonzero temperature, the transport rate $\Gamma_1$ of Sec.~\ref{secT} enters through $\Delta_1$, and the plasmon acquires the damping $\bOmega_i \simeq -\, \Gamma_1/[2\,(1 + 2\,\alpha)]$, independently of $\bbq$. The plasmon remains underdamped as long as $\bOmega_r > \Gamma_1/2$, i.e., for $\bbq \gtrsim \Gamma_1^2\, (1 + 2\,\alpha)/(2\,\beta)$, which lies below $10^{-5}$ even for $\bar T = 10^{-2}$. For $\bar T = 10^{-2}$ and $\bbq = 10^{-4}$, we find $\bOmega = (2.157 - 0.284\,i) \times 10^{-3}$, with $\Gamma_1/2 = 2.92\times 10^{-4}$.

\section{Nonzero temperature}
\label{secT}

\begin{figure}[t]
\centering
\includegraphics[width=0.72\textwidth]{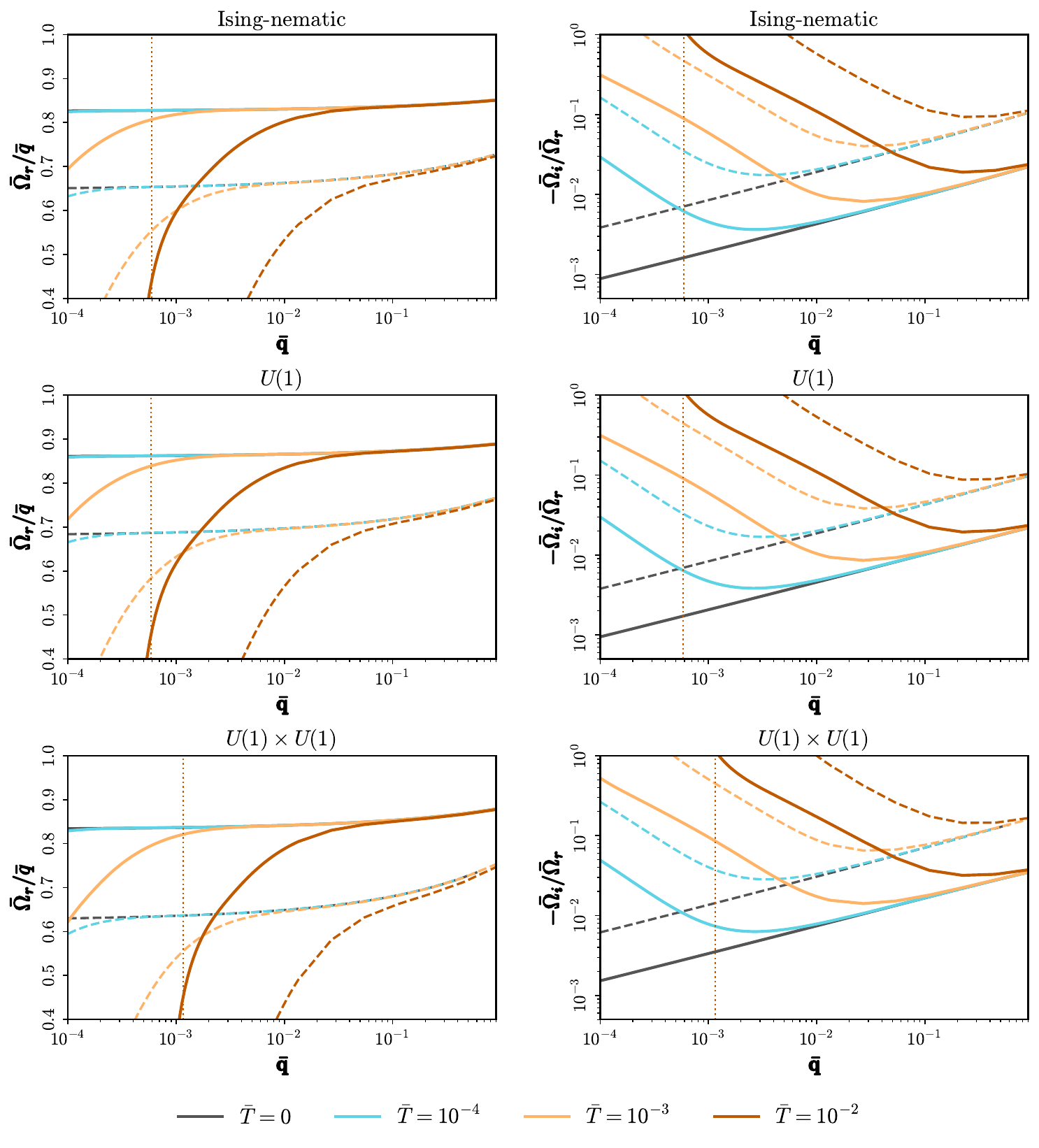}
\caption{Ising-nematic (top), single-$U(1)$ (middle), and $U(1)\times U(1)$ models at $\varphi = 0$ (bottom), at nonzero temperature: velocity (left) and damping ratio (right) of the zero sound (solid) and the shear mode (dashed). The dotted lines mark $\bbq = \Gamma_1$ for $\bar T = 10^{-2}$.\label{figT}}
\end{figure}

We extend the analysis to $T > 0$, following Ref.~\cite{kim_qbe}. The GLF at $T > 0$ is derived in Appendix~\ref{appT}, and it depends on $a = \alpha\, \bOmega$ and $a_T = \alpha\, \bar T$, where $\bar T = T/(v_F\, k_F)$. The thermal fluctuations of the gauge field change the structure of the chain in two ways.

First, the quasistatic transverse fluctuations with energies $|\nu| \ll T$ act as a random magnetic field. They produce the contribution $4\,\pi\, a_T \cos^2(\theta/2)/\sin^2(\theta/2)$ to $F^I$, which diverges for forward scattering. This is the origin of the divergent self-energy at $T > 0$ \cite{kim_qbe}. Since the collision integral contains only $u(\theta) - u(\tilde\theta)$, the divergence cancels, and the chain contains the finite damping rates
\begin{align}
\label{eqDeltaT}
\text{Im}\,\Delta_\ell \simeq \frac{4}{\sqrt 3}\, \ell^2 \,\alpha^{4/3}\, \Omega_*^{4/3} \quad (\ell \ll \ell_c) \,, \quad
\text{Im}\,\Delta_\ell \simeq 4\,\pi\, \alpha\, \bar T \left( 2\, \ell - 1 \right) \quad (\ell \gg \ell_c) \,,
\end{align}
for the gauge field, where $\Omega_*$ is given in Eq.~\eqref{eqomstar}. For $T \gg \Omega$, $\Omega_*^{4/3} \simeq 11.43\, T^{4/3}$, and the crossover angular momentum becomes $\ell_c \sim (\alpha\, \bar T)^{-1/3}$, in agreement with Ref.~\cite{kim_qbe}. For the Ising-nematic problem, the factor $2\,\ell - 1$ is replaced by $2\,\ell$. The real parts of the smooth channels, $\text{Re}\,\Delta_\ell \simeq 2\,a\,(2\,\ell - 1)$, are reduced by less than $10\%$ for $T \lesssim 10\, \Omega$. In the GDF, which is defined through the kinetic momentum (cf. Appendix~\ref{apphartree}), the static random field enters only through these angular differences, in accordance with the gauge-invariant formulation of Ref.~\cite{kim_qbe}.

Second, the rough channels no longer saturate. At $T = 0$, $\Delta_\ell \rightarrow F_0$ for $\ell \gg \ell_c$, which produces the band of the particle-hole continuum. At $T > 0$, $F_0$ is infinite, and $\text{Im}\,\Delta_\ell$ grows linearly with $\ell$. The chain therefore acquires an imaginary linear potential in the rough channels, all its eigenstates are normalisable, and the continuum of Sec.~\ref{secfl} is replaced by a sequence of discrete states with damping rates of order $\alpha\, \bar T\, \ell$. In particular, the $F_0$ model has no finite limit at $T > 0$ for the gauge field. For the Ising-nematic order parameter, the same divergence arises from the exchange of static bosons, and it is resolved by a thermal mass of the order parameter at the QCP \cite{damia2020, esterlis2021}. This mass is not generated by the fermion bubble, but by the self-interaction of the order parameter, and it scales as $M^2(T) \propto T \ln \!\left( 1/T \right)$ \cite{damia2020, esterlis2021}. It cuts off the forward-scattering divergence at angles $\theta \sim M(T)/k_F$ and restores a finite, though temperature-dependent, $F_0$. For the transverse gauge field, gauge invariance forbids such a mass, and the divergence of $F_0$ persists.

The relaxation rate of the $\ell = 1$ channel, $\Gamma_1 = \text{Im}\,\Delta_1 \simeq 26.4\, (\alpha\, \bar T)^{4/3}$ for $T \gg \Omega$, is the transport scattering rate of the fermions, which scales as $T^{4/3}$ \cite{leenag, kim_qbe}. The rates of the smooth channels scale as $\ell^2$, which reflects the dominance of small-angle scattering. For the single $U(1)$ and $\bar T = 10^{-4}$, $10^{-3}$, and $10^{-2}$, we find $\Gamma_1 = 1.27 \times 10^{-6}$, $2.73 \times 10^{-5}$, and $5.83 \times 10^{-4}$. The Ising-nematic values agree to within $2\%$, as $\Gamma_1$ is dominated by small-angle scattering, while the $U(1)\times U(1)$ theory at $\varphi = 0$ has twice these values, owing to $\alpha_I^{4/3} = 2\, \alpha_0^{4/3}$. For $\bbq \gg \Gamma_1$, the discrete modes are collisionless, and their properties approach those at $T = 0$. For $\bbq \lesssim \Gamma_1$, the system enters the hydrodynamic regime. Since $\Delta_{\ell \geq 2} \gg \bbq$ there, the sites $\ell \geq 2$ decouple, and the even sector reduces to $\left( 1 + d_1\,\alpha \right) \bOmega^2 + i\, \Gamma_1\, \bOmega = \bbq^2/2$, with $d_1 = 2$ for the gauge field and $d_1 = 4$ for the Ising-nematic problem. The zero sound ceases to propagate for $\bbq \lesssim \Gamma_1/\sqrt{2\,(1 + d_1\,\alpha)}$ and turns into the diffusive mode $\bOmega \simeq - \, i\, \bbq^2/(2\,\Gamma_1)$. This corresponds to the diffusion constant $D = v_F^2/(2\, \Gamma_1 v_F\, k_F)$, set by the transport rate. In the odd sector, the transverse current relaxes at the rate $\Gamma_1$, and the shear mode becomes overdamped at larger momenta than the zero sound, because its eigenvector has a larger weight in the channels $\ell \geq 2$.

Fig.~\ref{figT} shows the numerical solutions for the three models. In the overdamped regime, the branches have been followed by continuation of the self-consistency condition of Eq.~\eqref{eqselfcon} in the complex plane, down to the momentum where $\bOmega_r$ vanishes. For the single $U(1)$ and $\bar T = 10^{-4}$, the zero sound at $\bbq = 10^{-4}$ has $\bOmega = (8.585 - 0.257\, i) \times 10^{-5}$, compared with $(8.609 - 0.008\, i)\times 10^{-5}$ at $T = 0$. The thermal damping thus exceeds the collisional damping at $T = 0$ by more than an order of magnitude already for $\bar T \simeq \bbq$. This follows from Eq.~\eqref{eqomstar}, since the thermal and the zero-temperature contributions to $\Omega_*$ are equal only for $\Omega \simeq 12\, T$. For $\bar T = 10^{-2}$, the damping ratio of the zero sound exceeds unity for $\bbq \lesssim 6 \times 10^{-4}$, and its real part vanishes at $\bbq \simeq 4.2 \times 10^{-4}$, in agreement with the estimate $\Gamma_1/\sqrt{2\,(1 + 2\,\alpha)} = 4.0 \times 10^{-4}$. The shear mode is overdamped for $\bbq \lesssim 5 \times 10^{-3}$, and its real part vanishes at $\bbq \simeq 2 \times 10^{-3}$. The Ising-nematic modes behave in the same way, with nearly identical crossover momenta. For the $U(1)\times U(1)$ theory at $\varphi = 0$, the larger $\Gamma_1$ shifts all crossovers to momenta larger by a factor of about $2$. For $\bbq \gg \Gamma_1$, the velocities approach their values at $T = 0$, while the damping ratios remain enhanced by the thermal contribution to $\Omega_*$.

\section{Summary and outlook}
\label{secsum}

We have investigated the collective modes of two-dimensional critical Fermi surfaces coupled to transverse gauge fields, using the QBE for the generalised distribution function \cite{prange, kim_qbe, ips-qbe-coll}. We have considered a single $U(1)$ gauge field, relevant for spinon Fermi surfaces and composite Fermi liquids, and the $U(1)\times U(1)$ gauge theory of the deconfined Mott and metal-metal transitions, and we have compared both with the Ising-nematic critical Fermi surface.

The transverse vertex suppresses backscattering in the GLF, while the normalisation of the GLF follows from the self-consistency of the Landau damping. The projection onto the Pauli-allowed window fixes its frequency dependence and shows that the collisional damping has been overestimated in earlier work. The leading harmonic of the GLF is insensitive to the transverse vertex, and the $F_0$ model therefore hardly distinguishes the gauge field from the Ising-nematic order parameter. The full set of harmonics defines a tight-binding chain in angular-momentum space, whose on-site energies grow linearly in the smooth channels and saturate in the rough ones. For $\bbq \rightarrow 0$, this chain confines all its eigenstates, which yields an infinite family of linearly dispersing and weakly damped discrete modes. The exact mode condition separates these modes from the particle-hole continuum, which consists of states localised at two points of the Fermi surface. Besides the zero sound and its overtones, both problems host an odd-parity shear mode, which needs no threshold in the Landau parameters and corrects the earlier conclusion that the Ising-nematic odd sector has no collective modes. The self-consistent gauge field expels the transverse current, leaving a current-free shear deformation, while the spin-antisymmetric shear mode of spinful spinons retains a transverse spin current. The self-consistent order parameter of the Ising-nematic problem makes its collective modes depend on the direction of propagation relative to the nematic axes. For the $U(1)\times U(1)$ theory, the discrete modes vary along the RG fixed line, although the $F_0$ model does not. Towards the end point of the line, the narrower well binds fewer discrete modes, and the shear mode ceases to exist at large momenta. For charged fermions, the Coulomb interaction turns the zero sound into a weakly damped plasmon with the dispersion of a two-dimensional electron gas, whereas the $F_0$ model predicts a strongly damped mode. At nonzero temperatures, the forward-scattering divergence due to quasistatic gauge fluctuations cancels in the QBE, the particle-hole continuum is replaced by discrete damped states, and the modes cross over to a hydrodynamic regime controlled by the transport rate.

A natural extension is the half-filled Landau level, where the Coulomb interaction modifies the inverse gauge propagator from $q_\parallel^2$ to $|q_\parallel|$ \cite{hlr, kim_qbe}, and the density fluctuations couple to the gauge field through the Chern--Simons term. Others include the $U(2)$ gauge theory of Ref.~\cite{zou-chowdhury1}, the lifting of the fixed line by three-loop corrections \cite{ips-nfl-u1}, and Fermi surfaces of dimension higher than one \cite{ips-nfl-u1}. Further critical Fermi surfaces arise at the onset of incommensurate $2k_F$ charge-density-wave order \cite{ips-2kf}, at the Fulde--Ferrell--Larkin--Ovchinnikov quantum critical point \cite{ips-fflo}, at the onset of superradiance in cavities \cite{ips-cavity}, in the valley-polarised nematic state of twisted bilayer graphene \cite{ips-rafael}, and at charge-density-wave instabilities in fractionally filled moir\'e flat-bands \cite{ips-cdw-moire} (see also Ref.~\cite{ips-book}). When the critical boson connects only discrete patches of the Fermi surface, the GLF depends on the positions of both scattering partners, and the kinetic equation has to be solved on a discretised Fermi surface with the mode condition of Eq.~\eqref{eqselfcon}. In the moir\'e systems, the patches lie on several Fermi-surface sheets, whose relative oscillations have no counterpart for a single sheet. The static thermal fluctuations of the gauge field can also be treated nonperturbatively on a lattice, by sampling flux configurations and diagonalising the fermions for each of them, as done for static thermal phonons \cite{esterlis2019, murthy2023}. Experimentally, the shear mode couples to the transverse current response, for instance via transverse ultrasound attenuation \cite{Khoo_2019}, the spin-shear mode to the spin transport of candidate spin-liquid materials \cite{nave2007transport, chatterjee2015}, and the even sector to density-response probes \cite{debanjan}.

\appendix

\section{Generalised Landau-interaction function: vertex and normalisation}
\label{appvertex}

We derive the GLF of Eq.~\eqref{eqglf}, including its overall normalisation. The steps that do not involve the vertex are identical to those of Refs.~\cite{kim_qbe, ips-kazi, ips-qbe-coll}. In the Keldysh formalism, the one-loop (Fock) self-energies are $\Sigma^{\gtrless}(x, x') = i\, g^2\, G^{\gtrless}(x, x')\, D^{\gtrless}(x, x')$ \cite{kamenev}. At $T = 0$ and for bosons in equilibrium, $D^>(\nu, \bk) = 2\, i\, \Theta(\nu)\, \text{Im}\,D^R(\nu, \bk)$ and $D^<(\nu, \bk) = D^>(-\nu, \bk)$. The fermionic Green's functions enter through $\int d\xi_\bp\, G^<(\omega, \xi_\bp, \theta_\bp) = 2\,\pi\, i\, f(\omega, \theta_\bp)$ [cf. Eq.~\eqref{eqgdf}], together with $\int \frac{d^2 \bp}{(2\pi)^2} = N_0 \int d\xi_\bp \int \frac{d\theta_\bp}{2\pi}$. The integrals over $\xi_\bp$ and over the frequency of the internal fermion, which carry the measures $1/(2\pi)^2$ and $1/(2\pi)$, cancel the factors of $2\,\pi$ arising from $G^{\gtrless}$ and from the frequency integral of the loop. This leads to
\begin{align}
\label{eqsigmaless}
\Sigma^<(\omega, \theta_{\bk} ; \Omega, \bq)
& = - \, 2\, i\, N_0 \int \frac{d\theta_\bp}{2\,\pi} \, g^2(\theta_{\bk \bp})
\int_0^\infty d\nu \, \text{Im} \left[ D^R(\nu, \bk - \bp) \right]
f(\omega + \nu, \theta_\bp ; \Omega, \bq) \,, \nn
\Sigma^>(\omega, \theta_{\bk} ; \Omega, \bq)
& = - \, 2\, i\, N_0 \int \frac{d\theta_\bp}{2\,\pi} \, g^2(\theta_{\bk \bp})
\int_0^\infty d\nu \, \text{Im} \left[ D^R(\nu, \bk - \bp) \right]
\left[ f(\omega - \nu, \theta_\bp ; \Omega, \bq) - 1 \right] , \nn
\text{Re} \left[ \Sigma^R (\omega, \theta_{\bk} ; \Omega, \bq) \right]
& = - \, N_0 \int \frac{d\theta_\bp}{2\,\pi} \, g^2(\theta_{\bk \bp})
\int_{-\infty}^{\infty} d\nu \, \text{Re} \left[ D^R(\nu - \omega, \bk - \bp) \right]
f(\nu, \theta_\bp ; \Omega, \bq) \,,
\end{align}
where $g(\theta)$ is the vertex of Eq.~\eqref{eqvertex}. The momenta $\bk$ and $\bp$ lie on the Fermi surface. Hence, $D^R$ depends only on $|\bk - \bp| = 2\,k_F |\sin(\theta_{\bk\bp}/2)|$. For the Ising-nematic problem, $g^2(\theta)$ is replaced by the constant $e^2$.

In equilibrium, Eq.~\eqref{eqsigmaless} reproduces the self-energy of Eq.~\eqref{eqDsigma}. Using $\text{Im}\,\Sigma^R = (\Sigma^> - \Sigma^<)/(2\,i)$, we obtain $\text{Im}\,\Sigma^R(\omega) = N_0 \int \frac{d\theta_\bp}{2\pi}\, g^2 \int_0^{|\omega|} d\nu\, \text{Im}\,D^R(\nu, \bk - \bp)$. The angular integrals are dominated by $\theta_{\bk\bp} \sim (\chi \nu)^{1/3}/k_F$, where $g^2 \simeq e^2$, and they give
\begin{align}
\int \frac{d\theta_\bp}{2\,\pi}\, \text{Im}\,D^R(\nu, \bk - \bp) \simeq - \, \frac{\text{sgn}(\nu)}{3 \sqrt 3 \, k_F \, (\chi |\nu|)^{1/3}} \,, \quad
\int \frac{d\theta_\bp}{2\,\pi}\, \text{Re}\,D^R(\nu, \bk - \bp) \simeq - \, \frac{1}{3 \, k_F \, (\chi |\nu|)^{1/3}} \,.
\end{align}
Hence, $\text{Im}\,\Sigma^R(\omega) = - \, e^2 |\omega|^{2/3}/(4 \sqrt 3\, \pi\, v_F\, \chi^{1/3})$ and $\text{Re}\,\Sigma^R(\omega) = - \, e^2\, \text{sgn}(\omega)\, |\omega|^{2/3}/(4\, \pi\, v_F\, \chi^{1/3})$, in agreement with the patch calculation of Eq.~\eqref{eqDsigma}. This fixes the frequency measures in Eq.~\eqref{eqsigmaless}. Refs.~\cite{ips-kazi, ips-qbe-coll} contain the measure $d\nu/\pi$ in all three expressions, together with the damping coefficient $e^2 m/(\pi\, v_F) = 2\, \chi$. These two factors reduce the prefactor of the GLF from $4$ to $2/\pi$ (Ref.~\cite{ips-kazi}). The numerics of Ref.~\cite{ips-qbe-coll} have used the prefactor $1/\pi$.

Substituting Eq.~\eqref{eqsigmaless} into the linearised kinetic equation, integrating over $\xi_\bk$, and using $\int d\xi_\bk\, \delta G^< = 2\,\pi\, i\, \delta f(\omega, \theta)$, we obtain an equation for $\delta f(\omega, \theta)$ at each frequency $\omega$. The coefficient of $\delta f(\omega, \theta_{\bk\bq})$ is $\Omega - v_F\, |\bq| \cos\theta_{\bk\bq} - \Sigma^R(\omega + \Omega/2) + \Sigma^A(\omega - \Omega/2)$, which follows from $(G^R_+)^{-1} \delta G^< - \delta G^< (G^A_-)^{-1}$ with $G^{R/A}_\pm = G^{R/A}(\omega \pm \Omega/2)$. Its self-energy part describes the shift of the energies and the decay of the particle at $\omega + \Omega/2$ and of the hole at $\omega - \Omega/2$. The scattering-in terms, which arise from $\delta \Sigma^<$ and $\delta\, \text{Re}\,\Sigma^R$, contain the same kernels with $\delta f(\omega, \theta_{\bp\bq})$ \cite{kim_qbe}. Using $\text{Im}\,\Sigma^R(x) = N_0 \int \frac{d\theta_\bp}{2\pi}\, g^2 \int_0^{|x|} d\nu\, \text{Im}\,D^R(\nu)$ at $T=0$, the collision terms read $I_1 - I_2$, with
\begin{align}
I_1 & = - \,\text{sgn}(\Omega) \, N_0
\int \frac{d\theta_{\bp\bq}}{2\,\pi} \, g^2(\theta_{\bk \bp})
\left[ \delta f(\omega, \theta_{\bk\bq}) - \delta f(\omega, \theta_{\bp\bq}) \right]
\int_{\omega-|\Omega|/2}^{\omega+|\Omega|/2} d\nu \, \text{Re} \left[ D^R(\nu, \bk - \bp) \right] , \nn
I_2 & = i \, N_0
\int \frac{d\theta_{\bp\bq}}{2\,\pi} \, g^2(\theta_{\bk \bp})
\left[ \delta f(\omega, \theta_{\bk\bq}) - \delta f(\omega, \theta_{\bp\bq}) \right]
\left( \int_{0}^{|\omega + \Omega/2|} + \int_{0}^{|\omega - \Omega/2|} \right) d\nu \, \text{Im} \left[ D^R(\nu, \bk - \bp) \right] .
\end{align}
The vertex depends only on the angles. Hence, it factors out of the frequency integrals, which are the same as in the Ising-nematic case.

The kernels depend on $\omega$. Hence, the equation does not close for $u(\theta) = \int \frac{d\omega}{2\pi}\, \delta f(\omega, \theta)$ without a further step. At $T = 0$, the GDF of a collective mode is nonzero only within the Pauli window $|\omega| < |\Omega|/2$, where one of the energies $\omega \pm \Omega/2$ lies above and the other below the Fermi level. This follows from the drive term, which is proportional to $f_0(\omega + \Omega/2) - f_0(\omega - \Omega/2)$ (cf. Appendix~\ref{apphartree}). We therefore project the equation onto this window, i.e., we set $\delta f(\omega, \theta) = (2\,\pi/|\Omega|)\, \Theta(|\Omega|/2 - |\omega|)\, u(\theta)$ and integrate over $\omega$. The projection treats the scattering-out and scattering-in terms identically, and thus preserves the conservation laws encoded in $u(\theta) - u(\tilde\theta)$. Averaging the frequency integrals over the window yields triangular weights,
\begin{align}
\label{eqtriangle}
\int_{-|\Omega|}^{|\Omega|} d\nu \left( 1 - \frac{|\nu|}{|\Omega|} \right) \text{Re}\, D^R(\nu, k)
& = - \, \frac{2\,k}{\chi} \left[ \tan^{-1} B - \frac{\ln \!\left( 1 + B^2 \right)}{2\, B} \right] , \nn
2 \int_{0}^{|\Omega|} d\nu \left( 1 - \frac{\nu}{|\Omega|} \right) \text{Im}\, D^R(\nu, k)
& = - \, \frac{k}{\chi} \left[ \ln \!\left( 1 + B^2 \right) - 2 + \frac{2\tan^{-1} B}{B} \right] ,
\end{align}
where $B = \chi\, |\Omega|/k^3$, and we have used $\text{Re}\, D^R(\omega,k) = - \, k^4/(k^6 + \chi^2 \omega^2)$ and $\text{Im}\, D^R(\omega,k) = - \, \chi \, k \,\omega / (k^6 + \chi^2 \omega^2)$. With $k = 2\, k_F\, s$, $s = |\sin(\theta_{\bk\bp}/2)|$, and $B = b = \alpha\,|\bOmega|/s^3$, we obtain
\begin{align}
I_1 - I_2 = k_F \, v_F \int \frac{d\theta_{\bp\bq}}{2\,\pi}
\left[ u(\theta_{\bk\bq}) - u(\theta_{\bp\bq}) \right]
\frac{g^2(\theta_{\bk\bp})}{e^2} \, \frac{N_0\, e^2}{\chi\, v_F}\, F(\theta_{\bk\bp}, a) \,,
\end{align}
with $F(\theta, a)$ given in Eq.~\eqref{eqglf}, $N_0\, e^2/(\chi\, v_F) = 1$, and $\chi\, v_F\, k_F/(8\, k_F^3) = \alpha$. Dividing by $v_F\, k_F$ yields Eq.~\eqref{eqqbe}, with $F_{\rm g}(\theta) = \cos^2(\theta/2) \, F(\theta, a)$. The leading harmonic reproduces Eq.~\eqref{eqF0asym}. Equivalently, the window average of the self-energy term gives $-\,\frac{1}{|\Omega|} \int_0^{|\Omega|} dx\, [\Sigma^R(x) - \Sigma^A(x - |\Omega|)] = -\,\frac{6}{5}\, \Sigma^R(|\Omega|)$ for $\Sigma^R \propto |\omega|^{2/3}$, using the particle-hole symmetry of Eq.~\eqref{eqDsigma}.

Refs.~\cite{kim_qbe, ips-kazi, ips-qbe-coll} have closed the equation differently, by evaluating the window of $I_1$ at $\omega = 0$ and by replacing $|\omega \pm \Omega/2|$ in $I_2$ by $|\Omega|$. This leads to $F = 4\,s\,[\tan^{-1} \!\left( b/2 \right) + \frac{i}{2}\ln \!\left( 1 + b^2 \right)]$ and to $c = 2^{4/3} + 4\,i/\sqrt 3$ in Eq.~\eqref{eqF0asym}. The first step replaces the triangle by a box of the same area, which leaves the GLF unchanged for $b \ll 1$ and modifies $\text{Re}\,F_0$ by $5\%$. The second step evaluates the decay rates at the largest energy allowed in the window instead of averaging over it, and it replaces the factor $3/7$ of Sec.~\ref{secharm} by unity. It therefore overestimates $\text{Im}\,F_0$ by the factor $5/3$ and the damping rates of the smooth channels, $\text{Im}\,\Delta_\ell$, by the factor $7/3$, while the real parts are unaffected.

For the $U(1)\times U(1)$ model, the sum over the two gauge fields gives $g_c^2 \, D_c + g_s^2\, D_s$, with $g_\varsigma(\theta) = e_\varsigma \cos(\theta/2)$. Each term reproduces $F(\theta, \alpha_\varsigma \bOmega)$, up to the factor $N_0\, e_\varsigma^2/(\chi_\varsigma v_F) = 1/2$ arising from $\chi_\varsigma = 2\, e_\varsigma^2\, N_0/v_F$, which leads to Eq.~\eqref{eqglfu1u1}.

\section{Self-consistent gauge field within the Keldysh formalism}
\label{apphartree}

We derive the term that the coherent transverse gauge field adds to the QBE. We consider a collective mode with frequency $\Omega$ and momentum $\bq$, and we measure $\theta$ from $\bq$. In the Coulomb gauge, $\ba(\Omega, \bq) = a(\Omega, \bq)\, \hat{\mathbf e}_T(\bq)$, and the coupling of Eq.~\eqref{eqglobal} becomes $e\, \sin\theta\, a$ for fermions on the Fermi surface, since $\hat\bk \cdot \hat{\mathbf e}_T (\bq) = \sin\theta$ and $|\bq| \ll k_F$.

After the Keldysh rotation, the gauge field splits into its classical and quantum components, $a^{\rm cl}$ and $a^{\rm q}$ \cite{kamenev}. The bare part of the action is $- \int a^{\rm q}(-q)\, |\bq|^2 \, a^{\rm cl}(q)$ in real time, where the terms with $\Omega^2$ have been dropped, as in Eq.~\eqref{eqactu1}. Integrating out the fermions and expanding to first order in $a^{\rm q}$, as in the derivation of the Vlasov equations in Ref.~\cite{kamenev}, the integral over $a^{\rm q}$ enforces the classical equation of motion
\begin{align}
\label{eqampere}
|\bq|^2 \, \langle a(\Omega, \bq) \rangle = J_T (\Omega, \bq) \,,
\end{align}
which is Amp\`ere's law. Here, $J_T = - \, \delta H / \delta a$ is the transverse current, evaluated with the fermionic Green's functions in the presence of $\langle a \rangle$. The fluctuations of the gauge field around $\langle a \rangle$ are dressed by the fermion polarisation, which yields the propagator $D^R$ of Eq.~\eqref{eqDsigma} in the Fock self-energies of Appendix~\ref{appvertex}. In contrast, Eq.~\eqref{eqampere} contains the bare kernel $|\bq|^2$, because the response of the fermions to $\langle a \rangle$ is obtained explicitly from the kinetic equation. Using $D^R$ in Eq.~\eqref{eqampere} would count the polarisation bubble twice.

The coherent field produces the Hartree self-energy
\begin{align}
\delta \Sigma^R_{\rm H} (\theta) = \delta \Sigma^A_{\rm H} (\theta) = - \, e \sin\theta\, \langle a(\Omega, \bq) \rangle \,, \quad
\delta \Sigma^{\gtrless}_{\rm H} = 0 \,,
\end{align}
where the lesser and greater components vanish because the self-energy is local in time. The linearised Dyson equation for $G^<$ reads \cite{kim_qbe, ips-kazi}
\begin{align}
\label{eqdyson}
& \left[ G_0^{-1}(k_+) - G_0^{-1}(k_-) \right] \delta G^<
- \left[ \text{Re}\,\Sigma_0^R(k_+) - \text{Re}\,\Sigma_0^R(k_-) \right] \delta G^<
+ \left[ G_0^<(k_+) - G_0^<(k_-) \right] \delta\, \text{Re}\,\Sigma^R
\nn & - \left[ \Sigma_0^<(k_+) - \Sigma_0^<(k_-) \right] \delta\, \text{Re}\,G^R
+ \left[ \text{Re}\,G_0^R(k_+) - \text{Re}\,G_0^R(k_-) \right] \delta \Sigma^<
= I_{\rm coll} \,,
\end{align}
where $k_\pm = (\omega \pm \Omega/2, \bk \pm \bq/2)$, and $I_{\rm coll}$ is the collision term. The Fock parts of $\delta\,\Sigma$ and $I_{\rm coll}$ lead to $I_1$ and $I_2$ of Appendix~\ref{appvertex}. We now integrate each term containing $\delta\Sigma_{\rm H}$ over $\xi_\bk$ and $\omega$. The last term vanishes, because $\delta\Sigma^<_{\rm H} = 0$. The term with $\delta\,\text{Re}\,G^R = \text{Re}\big[ G_0^R(k_+)\, \delta\Sigma^R_{\rm H}\, G_0^R(k_-) \big]$ vanishes on integration over $\xi_\bk$, because both factors $G^R_0(k_\pm) = [\omega \pm \Omega/2 - \xi_{\bk \pm \bq/2} - \Sigma^R_0(\omega \pm \Omega/2)]^{-1}$ have their poles in the same half-plane of $\xi_\bk$. Since $\int d\xi_\bk\, G_0^<(\omega, \xi_\bk) = 2\,\pi\, i\, f_0(\omega)$ irrespective of the shift of $\xi_\bk$ by $\pm\, v_F\, |\bq| \cos\theta/2$, the third term gives
\begin{align}
\int \frac{d\omega}{2\,\pi} \int d\xi_\bk
\left[ G_0^<(k_+) - G_0^<(k_-) \right] \delta \Sigma^R_{\rm H}
= i\, \delta \Sigma^R_{\rm H} \int d\omega \left[ f_0(\omega + \Omega/2) - f_0(\omega - \Omega/2) \right]
= - \, i\, \Omega\, \delta \Sigma^R_{\rm H} \,.
\end{align}
The first term of Eq.~\eqref{eqdyson} gives $2\,\pi\, i\left( \Omega - v_F\, |\bq| \cos\theta \right) u(\theta)$. Thus, the coherent field adds $\Omega\, e \sin\theta\, \langle a \rangle /(2\,\pi)$ to the left-hand side of the kinetic equation for $u(\theta)$.

This term is the work done by the transverse electric field, $\mathbf E = - \,\partial_t \langle \ba \rangle = i\, \Omega\, \langle \ba \rangle$, on a fermion moving along $\hat\bk$. It is proportional to $\Omega$ rather than to $v_F\, |\bq| \cos\theta$, because the GDF is defined by an integral over the full range of $\xi_\bk$ and is therefore insensitive to a $\xi_\bk$-independent shift of the dispersion. In other words, $u(\theta)$ describes the displacement of the Fermi surface in terms of the kinetic momentum. A static and uniform vector potential, which is a pure gauge, therefore leaves $u(\theta)$ unchanged, and the collision integral acts on the gauge-invariant GDF. Had the kinetic equation been written for the canonical momentum distribution, the drive would have been $v_F\, |\bq| \cos\theta\, e \sin\theta\, \langle a \rangle$, and the collision integral would have relaxed the pure-gauge shift $e \sin\theta\, \langle a\rangle$ through the factor $F_0 - F_1 \neq 0$.

The current consists of the paramagnetic part, $e \int \frac{d^2\bk}{(2\pi)^2} \sin\theta\; \delta n_\bk$, and the diamagnetic part, $- \, e^2 \, n\, \langle a \rangle /(m\, v_F^2)$, where $n = k_F^2 /(4\,\pi)$ is the fermion density and $e/v_F$ is the electric charge. The GDF does not account for the static response of all the occupied states, $\delta n_\bk = f_0'(\xi_\bk)\, \delta \Sigma^R_{\rm H}$, which contributes $- \,\delta\Sigma^R_{\rm H}$ to $\int d\xi_\bk\, \delta n_\bk$ and which originates from the products $G^R G^R$ and $G^A G^A$ discarded in the $\xi_\bk$-integration \cite{kamenev}. Hence, $\int d\xi_\bk \,\delta n_\bk = 2\,\pi\, u(\theta) - \delta\Sigma^R_{\rm H}(\theta)$, and
\begin{align}
J_T = 2\,\pi\, e\, N_0 \int \frac{d\theta}{2\,\pi}\, \sin\theta\, u(\theta)
+ e^2 N_0\, \langle a \rangle \int \frac{d\theta}{2\,\pi}\, \sin^2\theta
- \frac{e^2\, n}{m\, v_F^2}\, \langle a \rangle
= 2\,\pi\, e\, N_0\, u_1 \,,
\end{align}
since $n/(m\,v_F^2) = N_0/2$. The static paramagnetic response cancels the diamagnetic term exactly, and the current is carried by the GDF alone. In the odd sector, $u(\theta) = 2\sum_\ell u_\ell \sin(\ell\,\theta)$, and only $u_1$ contributes.

Eq.~\eqref{eqampere} then gives $\langle a \rangle = 2\,\pi\, e\, N_0\, u_1/|\bq|^2$. Inserting it and dividing by $v_F\, k_F$, we obtain
\begin{align}
\label{eqqbeh}
\left( \bOmega - \bbq \cos\theta \right) u(\theta)
+ \frac{8\,\alpha}{\bbq^2}\, \bOmega \sin\theta \; u_1
+ \int_0^{2\,\pi} \frac{d\tilde\theta}{2\,\pi}
\left[ u(\theta) - u(\tilde\theta) \right] F_{\rm g} (\theta - \tilde\theta, \bOmega) = 0 \,,
\end{align}
where we have used $e^2 N_0/k_F^2 = 8\,\alpha$. Projecting onto $\sin \theta$ leads to Eq.~\eqref{eqhartree}. The new term does not involve the vertex $g(\theta)$ of the exchange processes. It involves only $\hat\bk \cdot \hat{\mathbf e}_T(\bq)$, which projects onto the $\ell = 1$ channel. The nematic analogue follows in the same way, with $\sin\theta$ replaced by the $d$-wave form factor $\cos(2\theta)$ and $|\bq|^2$ by the inverse static propagator of the order parameter at the QCP \cite{metlsach1}.

Eq.~\eqref{eqqbeh} can be checked against the Landau damping. Without the exchange terms, it describes free fermions in the self-consistent field. Its solution, $u(\theta) = - \, (8\,\alpha/\bbq^2)\, \bOmega \sin\theta\, u_1/(\bOmega - \bbq\cos\theta)$, is consistent only if
\begin{align}
1 = - \, \frac{8\,\alpha\, \bOmega}{\bbq^2} \int_0^{2\pi} \frac{d\theta}{2\,\pi}\, \frac{\sin^2\theta}{\bOmega + i\, 0 - \bbq\cos\theta}
\simeq \frac{8\,\alpha\, i\, \bOmega}{\bbq^3} \quad \text{for } |\bOmega| \ll \bbq \,,
\end{align}
i.e., $\bOmega = -\, i\, \bbq^3/(8\,\alpha)$, or $\Omega = - \, i\, |\bq|^3/\chi$. This is the pole of $D^R$ in Eq.~\eqref{eqDsigma}, with $\chi = e^2 N_0 / v_F$. The kinetic equation therefore reproduces the RPA propagator that enters the Fock terms, which confirms the value of $\chi$ and the use of the bare kernel in Eq.~\eqref{eqampere}. In the static limit, $\bOmega \rightarrow 0$, the term vanishes, which is the absence of a Meissner response in the normal state.

\section{Generalised Landau-interaction function at nonzero temperature}
\label{appT}

At $T > 0$, the derivation of Appendix~\ref{appvertex} goes through with the equilibrium bosonic distribution $n(\nu) = 1/(e^{\nu/T} - 1)$, i.e., $D^>(\nu, \bk) = 2\,i\, \text{Im}\,D^R(\nu, \bk) \left[ 1 + n(\nu) \right]$ and $D^<(\nu, \bk) = 2\,i\, \text{Im}\,D^R(\nu, \bk)\, n(\nu)$. The contributions of the nonequilibrium bosons still drop out, because the argument of Sec.~\ref{secqbe} relies only on $f_0(-\omega) = 1 - f_0(\omega)$, which holds at any temperature. At $T > 0$, the Pauli window of Appendix~\ref{appvertex} is smeared. The drive term is proportional to $f_0(\omega - \Omega/2) - f_0(\omega + \Omega/2)$, and we project onto this weight, normalised to unity. The frequency integrals of $I_1$ and $I_2$ then acquire the thermal weights
\begin{align}
\label{eqweightsT}
K_R(\nu) = \frac{L(\nu + \Omega) + L(\nu - \Omega) - 2\, L(\nu)}{|\Omega|} \,, \quad
K_I(\nu) = n(\nu) + \frac{L(\Omega - \nu) - L(-\nu)}{\Omega} \,, \quad
L(x) = \frac{x}{1 - e^{-x/T}} \,,
\end{align}
which replace $1 - |\nu|/|\Omega|$ in the first and second lines of Eq.~\eqref{eqtriangle}, respectively. Here, $L(x) = \int d\epsilon\, f_0(\epsilon) \left[ 1 - f_0(\epsilon + x) \right]$, and Eq.~\eqref{eqweightsT} follows from the window averages of $f_0(\nu + \omega - \Omega/2) - f_0(\nu + \omega + \Omega/2)$ and of $n(\nu) + f_0(\nu - \omega \mp \Omega/2)$, which are the thermal versions of the windows in $I_1$ and $I_2$. For $T \rightarrow 0$, $L(x) \rightarrow x\, \Theta(x)$, and both weights reduce to the triangle. With $s = |\sin(\theta/2)|$, $b = a/s^3$, $\tau = a_T/s^3$, where $a_T = \alpha\, \bar T$ and $\bar T = T/(v_F\, k_F)$, and $y = \chi\,\nu/k^3$, the GLF becomes
\begin{align}
\label{eqglfT}
F(\theta, a, a_T) = 4\, s \left[ \frac{1}{2} \int_{-\infty}^{\infty} dy\, \frac{K_R(y)}{1 + y^2}
+ i \int_{-\infty}^{\infty} dy\, \frac{y\, K_I(y)}{1 + y^2} \right] ,
\end{align}
where $K_{R,I}$ are expressed in the scaled variables, i.e., with $\Omega \rightarrow b$ and $T \rightarrow \tau$. The remaining integrals over $y$ are evaluated numerically, and Eq.~\eqref{eqglfT} reduces to Eq.~\eqref{eqglf} for $\tau \rightarrow 0$.

The classical, quasistatic fluctuations of the gauge field with $|\nu| \ll T$, for which $n(\nu) \simeq T/\nu$, contribute $\pi\,\tau$ to the second integral in Eq.~\eqref{eqglfT}, i.e., $F^I_{\rm th}(\theta) = 4\, \pi\, a_T/\sin^2(\theta/2)$. This term is not integrable at $\theta \rightarrow 0$. Consequently, every harmonic $F_\ell$ diverges at $T > 0$, which is the divergence of the fermion self-energy due to static transverse fluctuations found in Ref.~\cite{kim_qbe}. Since the collision integral contains only $u(\theta) - u(\tilde\theta)$, the QBE involves only the differences $\Delta_\ell = F_0 - F_\ell$, which remain finite. For the thermal term, $\int_0^{2\pi} \frac{d\theta}{2\pi} \left[ 1 - \cos(\ell\,\theta) \right] / \sin^2(\theta/2) = 2\,\ell$, and the factor $\cos^2(\theta/2)$ of the gauge kernel reduces this to $2\,\ell - 1$. We treat this contribution analytically and evaluate the harmonics of the remainder of Eq.~\eqref{eqglfT}, which is integrable, numerically.

For the smooth channels, $\ell \ll \ell_c$, we expand $1 - \cos(\ell\,\theta) \simeq \ell^2 \theta^2/2$, and the angular integral of $\theta^2\, \text{Im}\,D^R$ gives $\text{Im}\,\Delta_\ell \simeq (4/\sqrt 3)\, \ell^2 \alpha^{4/3}\, \Omega_*^{4/3}$, where
\begin{align}
\label{eqomstar}
\Omega_*^{4/3} = \frac{4}{3} \int_{-\infty}^{\infty} d\nu\, \text{sgn}(\nu)\, |\nu|^{1/3}\, K_I(\nu) \,.
\end{align}
For $T \ll \Omega$, $\Omega_*^{4/3} = \frac{3}{7}\, \Omega^{4/3}$, which reproduces Eq.~\eqref{eqDelta}. For $T \gg \Omega$, $K_I(\nu) \rightarrow -\,\nu\, n'(\nu) = (\nu/4T)/\sinh^2(\nu/2T)$, and $\int_0^\infty dx\, x^{4/3}/\sinh^2 x = 2^{-1/3}\, \Gamma(7/3)\, \zeta(4/3)$ gives $\Omega_*^{4/3} = \frac{8}{3}\, \Gamma(7/3)\, \zeta(4/3)\, T^{4/3} \simeq 11.43\, T^{4/3}$. The prescription of Ref.~\cite{kim_qbe}, with the weight $n(\nu) + f_0(\nu - \Omega)$ evaluated at the edge of the window, yields $\Omega_*^{4/3} \simeq 10.34\, T^{4/3}$ for $T \gg \Omega$ instead. The thermal damping is therefore much less sensitive to the frequency projection than the collisional damping at $T = 0$.

\section{Continuum ridge and overtones in the landscape of the mode condition}
\label{appland}

We collect the numbers underlying the interpretation of Fig.~\ref{figland} in Sec.~\ref{secfl} for all three models. The numbers refer to $\bbq = 0.01$, with $\alpha = 0.0325$ for the Ising-nematic and single-$U(1)$ models, and with the end point $\varphi = 0$ of the fixed line and $\alpha_0 = 0.0325$ for the $U(1)\times U(1)$ model, as in Fig.~\ref{figph}.

Since $M = \bOmega\, \mathbb{I} + B(\bOmega_r, \bbq)$, the smallest eigenvalue of $M$ vanishes at $\bOmega = - \,\mu_j$, where $\mu_j$ denotes an eigenvalue of $B$. The continuum roots at a given $\bOmega_r$ therefore follow from the eigenvalues with $- \,\text{Re}\,\mu_j = \bOmega_r$, and their damping is $- \,\bOmega_i = \text{Im}\,\mu_j$. Table~\ref{tabridge} compares this damping for $N = 80$, $120$, $400$, and $1000$ with $\text{Im}\,F_0 (\alpha\, \bOmega_r)$. For $N = 80$, which is the truncation of Fig.~\ref{figland}, and for $N = 120$, which is used for the discrete modes, the damping lies below $\text{Im}\,F_0$ in all three models. With increasing $N$, it approaches $\text{Im}\,F_0$, which it matches to within about $1\%$ for $N = 1000$. At a given $N$, the deviation is smallest for the $U(1)\times U(1)$ model, which is consistent with its larger coupling, $\alpha_c = 2^{3/2}\,\alpha_0$, since a larger coupling narrows the range of smooth channels. The ridge ends at the edge of the continuum, $\bOmega_r + \text{Re}\,F_0 = \bbq$, which lies at $\bOmega_r = 3.92\times 10^{-3}$, $4.05\times 10^{-3}$, and $4.11\times 10^{-3}$ for the Ising-nematic, single-$U(1)$, and $U(1)\times U(1)$ models, respectively.

\begin{table}[h]
\centering
\caption{Ising-nematic, single-$U(1)$, and $U(1)\times U(1)$ ($\varphi = 0$) models, $\bbq = 0.01$, even sector: damping $- \,\bOmega_i$ of the continuum roots of the truncated chain for several $N$, compared with $\text{Im}\,F_0 (\alpha\, \bOmega_r)$ (all in units of $10^{-3}$).\label{tabridge}}
\begin{tabular}{|l|c|c|c|c|c|c|}
\hline
model & $10^3\, \bOmega_r$ & $10^3\, \text{Im}\,F_0$ & $N = 80$ & $N = 120$ & $N = 400$ & $N = 1000$ \\
\hline
\multirow{4}{*}{Ising-nematic} & $0.5$ & $0.889$ & $0.436$ & $0.618$ & $0.851$ & $0.881$ \\
 & $1.0$ & $1.411$ & $0.870$ & $1.117$ & $1.373$ & $1.404$ \\
 & $2.0$ & $2.241$ & $1.664$ & $1.948$ & $2.209$ & $2.237$ \\
 & $3.0$ & $2.936$ & $2.637$ & $2.916$ & $2.991$ & $2.967$ \\
\hline
\multirow{4}{*}{single $U(1)$} & $0.5$ & $0.889$ & $0.435$ & $0.618$ & $0.851$ & $0.881$ \\
 & $1.0$ & $1.411$ & $0.870$ & $1.116$ & $1.372$ & $1.404$ \\
 & $2.0$ & $2.239$ & $1.663$ & $1.947$ & $2.207$ & $2.235$ \\
 & $3.0$ & $2.934$ & $2.122$ & $2.848$ & $2.969$ & $2.958$ \\
\hline
\multirow{4}{*}{$U(1)\times U(1)$} & $0.5$ & $0.889$ & $0.593$ & $0.731$ & $0.868$ & $0.885$ \\
 & $1.0$ & $1.411$ & $1.087$ & $1.243$ & $1.390$ & $1.407$ \\
 & $2.0$ & $2.239$ & $1.915$ & $2.078$ & $2.223$ & $2.237$ \\
 & $3.0$ & $2.933$ & $2.762$ & $2.912$ & $2.961$ & $2.949$ \\
\hline
\end{tabular}
\end{table}

For $\bbq \rightarrow 0$, the variables $w_0 = u_0/\sqrt 2$ and $w_\ell = (1 + \alpha\, d_\ell)^{1/2}\, u_\ell$ for $\ell \geq 1$ turn Eq.~\eqref{eqstarkchain} into $\bar v\, w_\ell = \sum_{\ell'} J_{\ell \ell'}\, w_{\ell'}$, with $\alpha \rightarrow \alpha_{\rm eff}$ for the $U(1)\times U(1)$ model. Here, $J$ is a real symmetric tridiagonal matrix with vanishing diagonal and the off-diagonal elements $J_{\ell, \ell+1} = 1/[2\, (1 + \alpha\, d_\ell)^{1/2} (1 + \alpha\, d_{\ell+1})^{1/2}]$ for $\ell \geq 1$, and $J_{01} = 1/[\sqrt 2\, (1 + \alpha\, d_1)^{1/2}]$ in the even sector. Since all off-diagonal elements are positive, $J$ is a Jacobi matrix, and the oscillation theorem quoted in Sec.~\ref{secfl} applies \cite{gantmacher-krein}. The factors $(1 + \alpha\, d_\ell)^{1/2}$ are positive, and $u_\ell$ therefore has the same sign changes as $w_\ell$. In all three models, the numerically obtained eigenvectors of the five leading modes in each sector change sign $0$, $1$, $2$, $3$, and $4$ times, in accordance with the theorem.

\begin{table}[h]
\centering
\caption{Ising-nematic, single-$U(1)$, and $U(1)\times U(1)$ ($\varphi = 0$) models, $\bbq = 0.01$: the five leading discrete modes in each sector, with $\sqrt{\langle \ell^2 \rangle} = (\sum_\ell w_\ell\, \ell^2)^{1/2}$, the weights $w_0$ and $w_1$ of the density and current channels (defined as in Fig.~\ref{figfs}), and the damping ratio.\label{tabisl}}
\begin{tabular}{|l|c|c|c|c|c|c|c|c|c|c|}
\hline
 & & \multicolumn{5}{c|}{even sector} & \multicolumn{4}{c|}{odd sector} \\
\cline{3-11}
model & $n$ & $10^3\, \bOmega$ & $\sqrt{\langle \ell^2 \rangle}$ & $w_0$ & $w_1$ & $- \,\bOmega_i/\bOmega_r$ & $10^3\, \bOmega$ & $\sqrt{\langle \ell^2 \rangle}$ & $w_1$ & $- \,\bOmega_i/\bOmega_r$ \\
\hline
\multirow{5}{*}{Ising-nematic} & $1$ & $8.307 - 0.036\,i$ & $1.4$ & $0.307$ & $0.423$ & $0.004$ & $6.630 - 0.127\,i$ & $3.2$ & $0.130$ & $0.019$ \\
 & $2$ & $5.837 - 0.228\,i$ & $4.8$ & $0.078$ & $0.053$ & $0.039$ & $5.233 - 0.340\,i$ & $6.4$ & $0.082$ & $0.065$ \\
 & $3$ & $4.815 - 0.453\,i$ & $7.9$ & $0.043$ & $0.020$ & $0.094$ & $4.467 - 0.573\,i$ & $9.5$ & $0.051$ & $0.128$ \\
 & $4$ & $4.201 - 0.693\,i$ & $11.1$ & $0.023$ & $0.008$ & $0.165$ & $3.971 - 0.819\,i$ & $12.7$ & $0.026$ & $0.206$ \\
 & $5$ & $3.785 - 0.946\,i$ & $14.4$ & $0.010$ & $0.003$ & $0.250$ & $3.621 - 1.079\,i$ & $16.2$ & $0.010$ & $0.298$ \\
\hline
\multirow{5}{*}{single $U(1)$} & $1$ & $8.657 - 0.040\,i$ & $1.5$ & $0.285$ & $0.427$ & $0.005$ & $6.969 - 0.130\,i$ & $3.2$ & $0.137$ & $0.019$ \\
 & $2$ & $6.085 - 0.236\,i$ & $4.7$ & $0.079$ & $0.058$ & $0.039$ & $5.456 - 0.348\,i$ & $6.3$ & $0.085$ & $0.064$ \\
 & $3$ & $4.997 - 0.465\,i$ & $7.8$ & $0.043$ & $0.022$ & $0.093$ & $4.634 - 0.584\,i$ & $9.4$ & $0.053$ & $0.126$ \\
 & $4$ & $4.345 - 0.708\,i$ & $11.0$ & $0.023$ & $0.009$ & $0.163$ & $4.104 - 0.834\,i$ & $12.6$ & $0.027$ & $0.203$ \\
 & $5$ & $3.905 - 0.964\,i$ & $14.3$ & $0.010$ & $0.003$ & $0.247$ & $3.734 - 1.097\,i$ & $16.0$ & $0.010$ & $0.294$ \\
\hline
\multirow{5}{*}{$U(1)\times U(1)$} & $1$ & $8.414 - 0.062\,i$ & $1.4$ & $0.313$ & $0.443$ & $0.007$ & $6.489 - 0.199\,i$ & $2.9$ & $0.168$ & $0.031$ \\
 & $2$ & $5.539 - 0.358\,i$ & $4.5$ & $0.083$ & $0.051$ & $0.065$ & $4.898 - 0.523\,i$ & $6.0$ & $0.093$ & $0.107$ \\
 & $3$ & $4.446 - 0.698\,i$ & $7.6$ & $0.041$ & $0.016$ & $0.157$ & $4.101 - 0.877\,i$ & $9.2$ & $0.047$ & $0.214$ \\
 & $4$ & $3.834 - 1.065\,i$ & $10.9$ & $0.016$ & $0.005$ & $0.278$ & $3.618 - 1.258\,i$ & $12.7$ & $0.016$ & $0.348$ \\
 & $5$ & $3.442 - 1.459\,i$ & $14.7$ & $0.004$ & $0.001$ & $0.424$ & $3.295 - 1.667\,i$ & $16.7$ & $0.003$ & $0.506$ \\
\hline
\end{tabular}
\end{table}

Table~\ref{tabisl} lists the five leading discrete modes in each sector. The overtones of the $U(1)\times U(1)$ model at $\varphi = 0$ are the most strongly damped, owing to $\alpha_I^{4/3} = 2\, \alpha_0^{4/3}$ (cf. Sec.~\ref{secu1u1}).

\bibliography{bibu1qbe}
\end{document}